\documentclass[fleqn,usenatbib]{mnras}

\usepackage{newtxtext,newtxmath}

\usepackage[T1]{fontenc}

\DeclareRobustCommand{\VAN}[3]{#2}
\let\VANthebibliography\thebibliography
\def\thebibliography{\DeclareRobustCommand{\VAN}[3]{##3}\VANthebibliography}

\usepackage{graphicx}	
\usepackage{amsmath}	
\usepackage{algorithm}
\usepackage{algpseudocode}
\usepackage{todonotes}
\usepackage{booktabs}
\usepackage{subcaption}   

\defcitealias{robotham2011MNRASGalaxyMassAssembly}{R11}
\defcitealias{yang2005MNRAShalobasedgalaxygroup}{Y05}

\title[The Kelpie groupfinder]{The Kelpie groupfinder: Algorithm and application to GAMA}

\author[Philipsborn et al.]{
Sam Philipsborn,$^{1}$\thanks{E-mail: s.philipsborn@sussex.ac.uk (SP)}
Jon Loveday$^{1}$,
Trystan S. Lambert$^{2}$,
Aaron S.G. Robotham$^{2}$,
Elmo Tempel$^{3,4}$, \newauthor and Claudia del P. Lagos$^{2}$
\\
$^{1}$Astronomy Centre, University of Sussex, Falmer, Brighton BN1 9QH, UK\\
$^{2}$International Centre for Radio Astronomy Research (ICRAR), M468, University of Western Australia, Crawley, WA 6009, Australia\\
$^{3}$Tartu Observatory, University of Tartu, Observatooriumi 1, 61602 Tõravere, Estonia\\
$^{4}$Estonian Academy of Sciences, Kohtu 6, 10130 Tallinn, Estonia
}

\date{Accepted XXX. Received YYY; in original form ZZZ}

\pubyear{\the\year{}}

\begin{document}
\label{firstpage}
\pagerange{\pageref{firstpage}--\pageref{lastpage}}
\maketitle

\begin{abstract}
The accurate identification of galaxy groups is essential for studies of galaxy environments and individual dark matter halos. In this paper, we present “Kelpie”, a new galaxy group finding algorithm. Kelpie is a halo-finder based method, but by using fixed, empirically motivated assumptions on the stellar-to-halo mass relation (SHMR), we generate dynamical per-galaxy links that align with finders in the Friends-of-Friends (FoF) family. This hybrid method allows a unified tuning method with the FoF group finder “Nessie”, furthering like-for-like performance comparisons on mock galaxy catalogues derived from the Shark semi-analytic model and IllustrisTNG simulation over the redshift range of $z < 0.3$. We find overall improvements of $\sim$15\% in completeness and $\sim$10\% in purity for Kelpie's group catalogues over Nessie's, with the gains largest at low multiplicity, where Kelpie groups are as reliable as Nessie groups containing one to two additional members. We also show that Kelpie is moderately insensitive to the specific SHMR assumed, as well as typical errors in stellar masses. We apply both group finders to the GAMA survey, finding consistent performance with application to mock catalogues. Finally we compare the Shark and GAMA group catalogues, with both Kelpie and Nessie showing a minor deficit of groups with halo masses $\sim10^{13}M_{\odot}h^{-1}$ in Shark, while only Kelpie suggests a slight overabundance of groups in Shark with halo masses $\gtrsim 10^{14.5}M_{\odot}h^{-1}$.
\end{abstract}



\section{Introduction}
\label{sec:intro}
In CDM cosmology, dark matter halos are defined as gravitationally bound regions of over dense matter that have decoupled from the expansion of the Universe \citep{gunn1972AInfallMatterClusters, press1974AFormationGalaxiesClusters}. Galaxy populations trace these underlying dark matter distributions (with bias; \citealt{kaiser1984AspatialcorrelationsAbell}), and in common interpretations of the galaxy-halo connection \citep{wechsler2018ARAAConnectionGalaxiesTheir}, have variations in their properties that depend on the mass, assembly history, and environment of the halo
they occupy. Galaxies that are gravitationally bound to one another are defined as sharing the same group.

Observational astronomers, not able to directly detect individual dark matter halos at the group scale, instead seek tracers that can be used to infer properties of the host dark matter halo of galaxy groups, and local environment of individual galaxies. Established tracers of the group and cluster scale dark matter distribution include radio/microwave (through the Sunyaev-Zel'dovich effect; \citealt{planckcollaboration2016APlanck2015results}), X-ray (via emission from the hot intragroup/cluster medium; \citealt{bulbul2024SRGeROSITAAllSky}), and optical (though the spatial distribution of galaxies). In the optical, groupfinding methods originated in \citet{abell1958ADistributionRichClusters, zwicky1968PCIoTCataloguegalaxiesclusters}, with quantitative methods following $\sim$20 years afterwards in the work of \citet{huchra1982AGroupsgalaxiesNearby}.  

Optical groupfinders since then have generally fallen into two categories, FoF and halo-based methods. We note that other schemes, such as Voronoi tessellation \citep{ramella2001AFindingGalaxyClusters}, and Bayesian point-process methods \citep{tempel2018ABayesiangroupfinder} have been used, but remain less popular than FoF and halo-based groupfinders. Red sequence finders also see widespread usage \citep{rykoff2014AredMaPPerAlgorithmSDSS}, but these are applied to the cluster scale where spectroscopic redshifts are often not available. On the group scale, spectroscopic surveys are essential for deciding on group membership, as redshift resolution of at least $\Delta v < \pm 30 \rm kms^{-1}$, or $\Delta z/(1 + z) < \pm 0.0001$, is needed to find bound pairs (Bellstedt et al. (submitted)). This is not possible with photometric redshifts, which normally have best case precisions of $\Delta z/(1 + z) \simeq \pm 0.01$ \citep{bilicki2018APhotometricredshiftsKiloDegree}. 

Since the late 1990's and early 2000s, the proliferation of redshift surveys has expanded the demand for, and exploitation of, group catalogues. These fall into three types; first wide-area, shallow surveys, such the 2 degree Field Galaxy Redshift Survey \citep[2dFGRS;][]{colless2001MNRAS2dFGalaxyRedshift}, the Sloan Digital Sky Survey \citep[SDSS;][]{york2000AJSloanDigitalSky} and the Two Micron All Sky Survey \citep[2MASS;][]{huchra2012A2MASSRedshiftSurvey, macri2019A2MASSRedshiftSurvey}, all of which had accompanying group catalogues built \citep{eke2004MNRASGalaxygroups2dFGRS, yang2005MNRAShalobasedgalaxygroup, berlind2006AJSSPercolationGalaxyGroups, crook2007AGroupsGalaxiesTwo, yangGalaxyGroupsSDSS2007, tempelMergingGroupsClusters2017, lambert2020MNRAS2MASSredshiftsurvey}. 

Next, pencil-beam surveys, generally deeper but of varying completeness, for example the VIMOS VLT Deep Survey \citep[VVDS;][]{fevre2005AVIMOSVLTDeep}, the DEEP2 Galaxy Redshift Survey \citep{newman2013ADEEP2GALAXYREDSHIFT}, zCOSMOS \citep{scoville2007AJSSCosmicEvolutionSurvey} and the Deep Extragalactic VIsible Legacy Survey \citep[DEVILS;][]{davies2018MNRASDeepExtragalacticVIsible}, which all had associated group catalogues constructed \citep{knobel2009AOPTICALGROUPCATALOG, cucciati2010AVIMOSVLTdeepsurvey, gerke2012ADEEP2GALAXYREDSHIFT, bravoDeepExtragalacticVIsible2025}.

Finally, we have intermediate sized redshift surveys, that go moderately deep over moderate areas, and are characterised by their high spectroscopic completeness. GAMA \citep{driver2022MNRASGalaxyMassAssembly} is the main survey in this category, and has the GAMA Galaxy Group Catalogue 
(G3Cv1; \citealt{robotham2011MNRASGalaxyMassAssembly}) (hereafter \citetalias{robotham2011MNRASGalaxyMassAssembly}). 

FoF finders \citep{berlind2006AJSSPercolationGalaxyGroups, robotham2011MNRASGalaxyMassAssembly, duarte2014MNRASHowwelldoesb,tempel2016AFriendsoffriendsgalaxygroup, lambert2020MNRAS2MASSredshiftsurvey, hutchens2023ARESOLVEECOGas, lambert2025NessieRustPoweredFast} are percolation-like algorithms that search for "friends" within a set linking length. Halo-finders, defined first in \citet{yang2005MNRAShalobasedgalaxygroup} (hereafter \citetalias{yang2005MNRAShalobasedgalaxygroup}), are characterised by the assumption of underlying dark matter clustering properties, and a halo mass function from which to reverse abundance match halo masses onto galaxy groups \citep{yang2005MNRAShalobasedgalaxygroup, yangGalaxyGroupsSDSS2007, tinker2011AreHaloGalaxy, munoz-cuartas2012MNRASGalaxygroupshaloes, tinker2020SelfCalibratingHaloBasedGalaxy, yangExtendedHalobasedGroup2021}. 


Comparisons of FoF and halo-based methods have been made before \citep{campbell2015MNRASAssessingColourdependentOccupation, mariniDetectingClustersGroups2024}, with suggestions made on how to improve the interpretation and application of groupfinders. In \citet{campbell2015MNRASAssessingColourdependentOccupation} three groupfinders \citep{yang2005MNRAShalobasedgalaxygroup, tinker2011AreHaloGalaxy, berlind2006AJSSPercolationGalaxyGroups} were compared and produced broadly similar results, although the halo-finders \citep{yang2005MNRAShalobasedgalaxygroup, tinker2011AreHaloGalaxy} tracked the mock catalogues more closely, with the FoF finder \citep{berlind2006AJSSPercolationGalaxyGroups} fusing together groups more frequently. The authors attribute this discrepancy mainly to the inconsistent halo definition that each finder was tuned on, and the one used in their mock catalogue. \citet{campbell2015MNRASAssessingColourdependentOccupation} also highlight the need to forward model the groupfinding process, given that group finding errors affect the final group catalogues in non trivial ways. In \citet{mariniDetectingClustersGroups2024} the performance of three groupfinders \citep{yang2005MNRAShalobasedgalaxygroup, robotham2011MNRASGalaxyMassAssembly, tempel2016AFriendsoffriendsgalaxygroup} was compared on mock galaxy catalogues of the Magneticum simulation \citep{dolag2026EncyclopediaMagneticumScaling}. The groupfinders performed broadly comparably given the generous matching scheme; groups were matched if they were within the same cylinder with radius $< R_{200}$ and length $\Delta z < 0.003$. In the same paper \citet{mariniDetectingClustersGroups2024} emphasise the biases in dynamical group mass estimation that arise from interloper contamination, and advocate a move towards using stellar mass-to-halo mass relation (SHMR) or luminosity-to-halo mass relation (LHMR). This is in agreement with \citet{vazquez-mataGalaxyMassAssembly2020} who find in the case of a $r_{\rm SDSS}$ LHMR a tighter correlation with fiducial halo masses in a mock catalogue than a dynamical mass estimate. \citet{vankempen2025GroupTherapyHalos} arrive at similar conclusions, although recommend the use of an SHMR in surveys with redshift limits of $z<0.3$ and where model dependence is less consequential in the interpretation of results. Systematic uncertainties in the derived halo mass can bias inferred relations between baryon components and halo mass, which can prevent us from testing astrophysical models \citep{chauhan2021MNRASUnveilingatomichydrogen}.

GAMA has proved an excellent test bed for astrophysical models, having been designed with galaxy group science in mind \citep{driver2011MNRASGalaxyMassAssembly}. GAMA has enabled numerous studies in cosmology and environmental effects on galaxy evolution, notably the empirical measurement of the halo mass function (HMF) of \citet{driverEmpiricalMeasurementHalo2022}. Galaxy-group correlation functions have shown that group profiles have a strong dependence on scale and group mass on scales $r_{\perp} \gtrsim$ 1Mpc$h^{-1}$ \citep{riggsGalaxyMassAssembly2021}, and galaxy- group clustering in redshift space has been used to test the halo streaming model \citep{hangGalaxyMassAssembly2022}. In galaxy evolution, studies using GAMA have examined the dependence of star formation rates on group environment \citep{barsanti2018AGalaxyMassAssembly}, as well as metallicity \citep{sotillo-ramos2021MNRASGalaxymassassembly}, and the environmental quenching of central and satellite galaxies \citep{davies2019MNRASGalaxyMassAssembly}. Resolved galaxy studies too have used GAMA groups to examine environmental effects, for instance on the star formation rate concentration \citep{wang2022MNRASSAMIGalaxySurvey} and galaxy spin \citep{croom2024MNRASSAMIGalaxySurvey}.

GAMA is set to be succeeded by the Wide Area Vista Extragalactic Survey \citep[WAVES;][]{driver4MOSTConsortiumSurvey2019}. WAVES will observe $\sim$2.5 million galaxies over the deep and wide subsurveys (Bellstedt et al. (submitted)) on the 4-metre Multi-Object Spectroscopic Telescope \citep[4MOST;][]{dejong4MOSTProjectOverview2019}. The stated goal is to gain a completeness of $>$90\%, over a volume large and deep enough to evaluate the halo mass function down to $10^{12}M_{\odot}h^{-1}$, investigate filamentary structure and void statistics, as well as quantify the effects lower-mass host halo occupation has on star-formation rates and galaxy structure. In order to achieve many of these goals, groupfinders are required. This paper aims to partially meet these goals, designing a halo-finder to complement those of the FoF finders Nessie \citep{lambert2025NessieRustPoweredFast}, the Gas in Galaxy Groups (G3) groupfinder \citep{hutchens2023ARESOLVEECOGas} and Sakteos et al. (in prep.).

Our motivation is to build an open source, flexible groupfinding framework that incorporates stellar/luminosity-halo mass relations, while keeping to an empirical (non-abundance matching) framework. This algorithm should also be suitable for use in forward modelling, meaning the code should be easy to deploy and re-tune.

The outline of the paper is as follows; in the next section we outline the datasets used in the tuning, evaluation and application of our groupfinders. In Section \ref{sec:kelpie} we outline the algorithm and tuning method of Kelpie\footnote{\url{https://github.com/sampsussex/kelpie}}, and in Section \ref{sec:nessie} we describe the benchmark groupfinder Nessie \citep{lambert2025NessieRustPoweredFast}. In Section \ref{sec:mock_application} we present the results of the application of the groupfinders to the mock catalogues, and finally, in Section \ref{sec:gama_application}, we apply our groupfinders to the GAMA survey, for which this is the first application of a halo-based groupfinder. We adopt the Planck 15 \citep{collaboration2016APlanck2015results} cosmology, with the Hubble constant H$_0$ set to $67.51$ km s$^{-1}$Mpc$^{-1}$, and matter density $\Omega_{M}$ to 0.3121. This cosmology is adopted for the rest of this work, unless otherwise specified.

\section{Data}
We make use of three datasets in this study; two simulated and one observed. For our simulated datasets we require lightcones, to keep the algorithmic implementations consistent, and prefer simulations with individual subhalo and satellite galaxy tracking, to avoid the simplifications of satellite galaxy placement such as in the GALFORM mock catalogs \citep{springel2005NSimulatingjointevolution, bower2006MNotRASBreakinghierarchygalaxy} used in \citetalias{robotham2011MNRASGalaxyMassAssembly}. Therefore, we use the mocks from the Shark semi-analytic model \citep{lagos2018MNRASSharkintroducingopen, lagos2024MNRASQuenchingmassivegalaxies}, and a reformatted snapshot of IllustrisTNG's TNG300 run at z = 0.2 \citep{nelson2018MNRASFirstresultsIllustrisTNG}. The observational dataset is GAMA.

\begin{figure}
    \centering
    \includegraphics[width=\columnwidth]{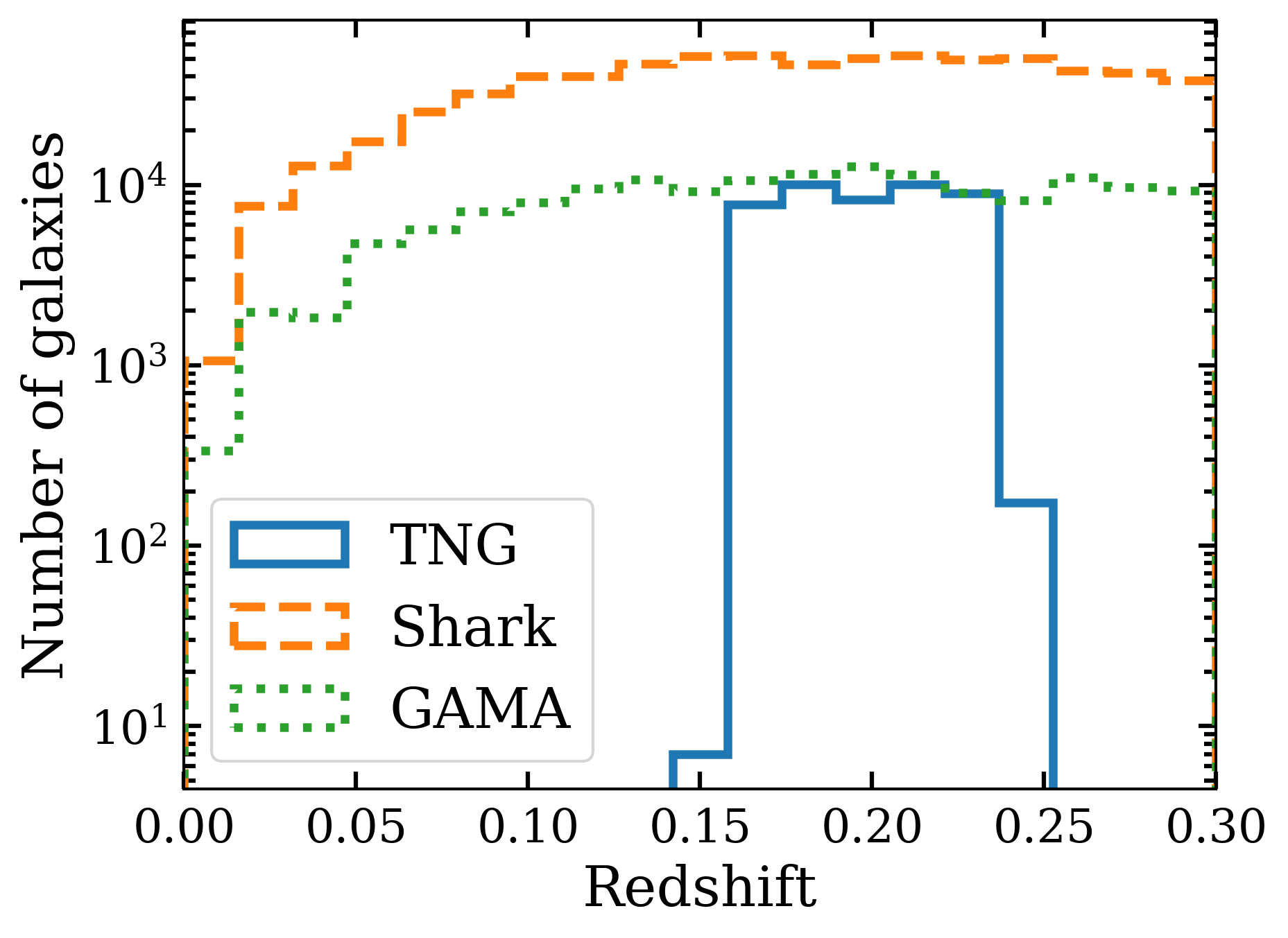}
    \caption{A histogram of galaxy redshifts, from our two mock datasets, drawn from Shark and TNG300, alongside our observational dataset GAMA. These are the number counts in redshift bins of samples limited to $r_{\rm VST} < 19.65$ in the case of Shark and GAMA, and $r_{\rm SDSS} < 19.65$ in the case of TNG. The Shark footprint is of $\sim$1100 sq deg, whereas GAMA is $\sim$230 sq deg and TNG $\sim$255 sq deg.}
    \label{plot:hist_samples}
\end{figure}

\subsection{GAMA}
\label{sec:data_gama}
GAMA \citep{driver2022MNRASGalaxyMassAssembly} gathered 248 682 redshifts over 131 nights of observations using AAOmega on the Anglo-Australian Telescope, where each field was visited multiple times to reach the high level of completeness \citep{robotham2010P&ASAGalaxyMassAssembly}. 
We choose to use GAMA4 data release 4, using galaxies with $r_{\rm VST} < 19.65$, to which the survey is $> 95\%$ complete \citep{bellstedtGalaxyMassAssembly2020}. We are utilising the 4 GAMA fields G09, G12, G15, and, G23, covering ~230.6 sq degrees. 
We use the same \textit{k-e} correction as \citetalias{robotham2011MNRASGalaxyMassAssembly}, assuming the \textit{k-e} corrections for $r_{\rm VST}$ are approximately equivalent to $r_{\rm SDSS}$. This takes the form of a \citet{lin1999ACNOC2FieldGalaxy} style parametrisation of the median \textit{k-e} correction found from \texttt{kcorrectv4.2} \citep{blanton2007AKcorrectionsfiltertransformations}. 
We take our observed data sample from the \texttt{gkvSciencev02} DMU\footnote{Available on the GAMA website: \href{https://www.gama-survey.org}{https://www.gama-survey.org}}, selecting on \texttt{SC $>=$ 7, NQ $>$ 2, 0.002 $<$ redshift $<$ 0.3}. This generates a sample of 152 236 galaxies with a median redshift of 0.182. 

We also make use of the \texttt{ProSpect} GAMA4 DMU \citep{robotham2020MNRASProSpectgeneratingspectral, bellstedt2020MNRASGalaxyMassAssembly}. This DMU contains, for galaxies with a secure redshift in the equatorial and G23 regions; stellar masses and star formation rates, as well as dust parameters and metallicities that were derived through SED fitting. A complete description is found in \citet{bellstedt2020MNRASGalaxyMassAssembly}. In short, the imaging data was processed by \texttt{ProFound} \citep{robothamProFoundSourceExtraction2018}, with source data from GALEX, VST
KiDS, VISTA VIKING, WISE and Herschel-ATLAS. Measured flux errors were appropriately increased to ensure a statistically acceptable representation of the SED data, accounting for SED fitting systematics and underestimated errors. The WISE W3 band was omitted from the fitting process since at these wavelengths the flux is strongly affected by polycyclic aromatic hydrocarbon (PAH) emission, the modelling for which is prone to large systematics. This SED fitting used stellar population templates from \citet{bruzual2003MNRStellarpopulationsynthesis}, with a dust attenuation law from \citet{charlot2000ASimpleModelAbsorption}, and a dust re-emission model using \citet{dale2014ATWOPARAMETERMODELINFRARED} FIR templates. A \citet{chabrier2003PASPGalacticStellarSubstellar} initial mass function was used. An AGN component is not included in the model fits. The star formation history was parametrised using a skewed Normal distribution, which was truncated at early times to fix star formation to 0 at a look back time of 13.4 Gyr. The gas phase metallicity history was fit using a custom function described in Appendix B in \citet{bellstedt2020MNRASGalaxyMassAssembly}.
We use the \texttt{StellarMass\_50} column from this DMU for our study. 
\label{sec:data}
\subsection{Shark}
\label{sec:Shark}
In order to tune and evaluate the characteristics of Kelpie and Nessie, we use Shark, the semi-analytic model of galaxy formation \citep{lagos2018MNRASSharkintroducingopen}. Shark builds self consistent predictions from the far infrared (FIR) to far ultraviolet (FUV), incorporating baryonic physics that are understood to drive galaxy formation and evolution. In this paper we use the latest version of the model (Shark \texttt{v2.0}; \citealt{lagos2024MNRASQuenchingmassivegalaxies}) with the parameters and settings described in \citet{lagos2026Brightstarforminggalaxies}.

\citet{lagos2019MNRASfarultravioletfarinfraredgalaxy, lagos2020MNRASPhysicalpropertiesevolution} presented FUV to FIR predictions for Shark, generated by combining the generative SED modelling of \texttt{ProSpect} \citep{robotham2020MNRASProSpectgeneratingspectral} with a dust attenuation model based on the radiative transfer prescription of \citet{trayford2020MNRASFadegreysystematic}. The SEDs assume a \citet{chabrier2003PASPGalacticStellarSubstellar} initial mass function and the \citet{bruzual2003MNRStellarpopulationsynthesis} stellar population templates. Overall, the model is consistent with observations of number counts from the FUV to FIR \citep{lagos2019MNRASfarultravioletfarinfraredgalaxy}, and the redshift distribution of sources selected in the FIR \citep{lagos2020MNRASPhysicalpropertiesevolution}. In \citet{bravo2020MNRASrestframeluminosityfunctions} extensive comparisons of the optical colour distribution of galaxies at $z<0.5$ were made between GAMA and Shark, finding broad agreement. The $N$-body simulation used in generating the mock was the L210N1536 (medi-SURFS) run in the \textsc{Surfs} simulation suite \citep{elahi2018MNRASSURFSRidingwaves} that has been reprocessed with using the SWIFT code \citep{schaller2024MNRASSWIFTmodernhighlyparallel}. The medi-Surfs simulation has a box size of 210 cMpc/$h$, and evolves 1536$^3$ particles of mass $2.21 \times 10^8M_{\odot}/h$. 
The mock galaxy catalogue we use was drawn from a lightcone assembled using methodology described in \citet{chauhan2019MNRASvelocityfunctiontest}. The mock catalogue covers an area $~1100$ of sq deg, and additional cuts are applied on the dust attenuated \texttt{mag\_r\_VST $<$ 19.65, redshift\_observed $<$ 0.3, and mass\_stellar\_total $>$ $10^8 M_{\odot}h^{-1}$}. We choose this to give a sample approximately representative of the GAMA survey, but over a large enough volume to reduce the noise in tuning and evaluating the groupfinders.  

The Shark fiducial group catalogue is built from FoF groups identified using only the dark matter particles, with a linking length of 0.2 times the mean inter-particle separation. We identify galaxies with the subhalos found by \texttt{HBT-HERONS} \citep{moreno2025Assessingsubhalofinders, chandro-gomez2025MNRASaccuracydarkmatter}, a subhalo history tracker that follows the most bound particles of each subhalo. This allows it to track subhalos that become deeply embedded within larger ones, where their kinematics can differ greatly from those of their host despite occupying the same region of space. \texttt{HBT-HERONS} also assigns subhalos to its own groups, which are subsets of the FoF groups, but we do not use this membership and instead assign galaxies to the FoF group in which they reside. In observations, redshift space distortions, principally the Fingers of God effect \citep{jackson1972MNotRASCritiqueReessTheory}, together with our inability to measure transverse peculiar velocities, prevent us from separating embedded subhalos from their hosts in this way, so the FoF groups are a more appropriate definition against which to compare observed groups.
A consequence of our choice to use the initial FoF groups is that we need to redefine some of the group properties in terms of the \texttt{HBT-HERONS} outputs. As such, we define the halo centre to be the galaxy with the largest stellar mass within a FoF halo. We also define the halo mass to be the sum of all the masses of the unique \texttt{HBT-HERONS} identified groups within the larger FoF halo. 

\subsection{IllustrisTNG}
\label{sec:TNG}
We use a single snapshot of the TNG300 run of  IllustrisTNG simulation suite \citep{nelson2018MNRASFirstresultsIllustrisTNG, pillepich2018MNRASFirstresultsIllustrisTNG, springel2018MNRASFirstresultsIllustrisTNG, naiman2018MNRASFirstresultsIllustrisTNG, marinacci2018MNRASFirstresultsIllustrisTNG}. This is available publicly through the TNG data release \citep{nelson2021IllustrisTNGSimulationsPublic}. TNG300 is a cosmological magnetohydrodynamical simulation run with the moving-mesh code \texttt{AREPO} \citep{springel2010MNRASpursimuove}, evolving $2500^3$ dark matter particles of mass $5.9 \times10^7M_{\odot}$ with $2500^{3}$ initial gas cells of mass $1.1 \times 10^{7}M_{\odot}$ over a periodic box of size $205$ Mpc$h^{-1}$. We draw our sample from the TNG300 (particle) group catalogues, in which halos are identified by a FoF algorithm run on the dark matter particles with a linking length of 0.2 times the mean inter-particle separation. Star, gas and black hole particles are assigned to the group of their nearest dark matter neighbour. Gravitationally bound substructures, subhalos, are identified using \texttt{SUBFIND} \citep{springel2001MNRASPopulatingclustergalaxies, dolag2009MNRASSubstructureshydrodynamicalcluster}. These we consider as galaxies, and give the dust attenuated $r_{\rm SDSS}$ band magnitudes for each, taken from the catalogues of \citet{nelson2018MNRASFirstresultsIllustrisTNG}. These are generated using the FSPS stellar population synthesis code \citep{conroy2009APROPAGATIONUNCERTAINTIESSTELLAR, conroy2010APROPAGATIONUNCERTAINTIESSTELLAR, foreman-mackey2014pythonfspsPythonbindings} with the Padova isochrones, MILES stellar library, and assume a \citet{chabrier2003PASPGalacticStellarSubstellar} initial mass function. Dust attenuation is modelled in two components, the first applies the attenuations from  unresolved dust in birth clouds and the diffuse interstellar medium for which the \citet{charlot2000ASimpleModelAbsorption} prescription is used, and the second for resolved dust along the line of sight, for which the internal dust model of \citet{calzetti1994ADustextinctionstellar} is adopted, alongside the \citet{cardelli1989Arelationshipinfraredoptical} extinction curve and a dust-to-metal scaling that depends on gas metallicity and redshift.

In order to construct a pseudo lightcone, we place the $z=0.2$ snapshot at the corresponding distance from the observer, with the centre of the box at an RA of $180^\circ$ deg and a Dec of $0^\circ$. We generate `cosmological' redshifts from the Hubble flow, and define an additive term from the peculiar velocities of galaxies to get an `observed' redshift. The $r_{\rm SDSS}$ absolute magnitudes are then converted to apparent magnitudes using the distance modulus and the \textit{k-e} correction defined in Section \ref{sec:data_gama}. We filter for subhalos that have more than 200 star particles, and set a limit of apparent $r_{\rm SDSS}$ magnitude < 19.65, in line with $r_{\rm VST}$ of GAMA DR4 \citep{driver2022MNRASGalaxyMassAssembly}.  Finally, we clip the box at $172^\circ < \rm RA < 188^\circ $ and $-8^\circ < \rm Dec < 8^\circ $. This leaves us with 45 258 galaxies over $\sim255$ sq deg, in a redshift range of 0.157 - 0.244, where the redshift limits are set by both the peculiar velocities and positions of galaxies at the edges of the snapshot box. We note that in this manipulation we assume the IllustrisTNG cosmology (H$_0$ = $67.74$ km s$^{-1}$Mpc$^{-1}$, $\Omega_{M}$ = 0.3089), also from the Planck 15 results \citep{collaboration2016APlanck2015results}. A histogram of galaxy counts, across our Shark, TNG300 and GAMA sample is found in Figure \ref{plot:hist_samples}. This additional TNG300 mock should suffice to confirm that groupfinder performance is not confined to a single simulation and mock galaxy catalogue. We still favour performing our analysis on Shark, owing to its full lightcone.

\section{Kelpie}
\label{sec:kelpie}

Kelpie is a halo-finder based method, building on the prescriptions of \citetalias{yang2005MNRAShalobasedgalaxygroup}, but we frame it as a more flexible version of FoF in which each link is dynamic at the per-galaxy level. By fixing the group-mass scaling through empirically motivated assumptions on the SHMR, the linking lengths per galaxy become predefined, aligning with an FoF framework. Indeed, they must still be tuned in the same way as FoF. However, folding the SHMR into the linking makes the tuned linking lengths more physically meaningful, albeit sensitive to additional assumptions. In addition we use explicit iteration until convergence is achieved, compared to the one-pass of classic FoF. In this section we show the construction of the two parameter model that balances plane of sky and LoS linking, that is then tuned against a bijective matching scoring system defined in the FoF based \citetalias{robotham2011MNRASGalaxyMassAssembly} groupfinder.

We also define the overdensity ratio with respect to the mean matter density ($\Delta$) to be $200$ in this study. When discussing the mass of a dark matter halo, $M_{h}$, we mean the $M_{200}$ halo mass, i.e. the mass enclosed by a halo that is 200 times the background mean matter density. 
\subsection{Algorithm}
\label{sec:keplie_algo}
To construct galaxy groups, we need to be able to define for a group at a given mass $M_h$, and a galaxy of a given separation, a number that expresses our confidence that said galaxy belongs to said group. We can then compare our confidence against a threshold that we tune to decide if the galaxy should be considered a group member. Expressed mathematically, we evaluate
\begin{equation}
P_M(\beta, \theta, z, \Delta z,M_{h}) > \alpha ,
\end{equation}
for each group and galaxy candidate, where $\theta$ is the angular separation between galaxy and group centre, $\Delta z$ is the redshift separation, and $z$ the redshift of the galaxy group centre. $\alpha$, $\beta$ are tunable parameters that we define in more detail later in this section. One of the insights from \citetalias{yang2005MNRAShalobasedgalaxygroup} is that we are able to express $P_M$ in the following way:
\begin{equation}
\label{eq:PM}
    P_M(\beta, \theta, \Delta z, z, M_{h}) = \frac{H(z)}{c}\, \frac{\Sigma_{\rm NFW}(\theta,z, M_{h})}{\bar{\rho}}\; p(\beta, \Delta z, z, M_{h}).
    \end{equation}
The quantity $P_M$ is a pseudo, rather than a true probability. It is more accurately described as an estimate of the instantaneous density of a halo's matter distribution at a given distance in $\theta, \Delta z$. $\Sigma_{\rm NFW}$ is the density on the plane of the sky corresponding to a NFW profile \citet{navarro1996AJStructureColdDark}. $p(\beta, \Delta z, M_{h})$ gives the probability of membership along the line of sight (LoS). Finally $H(z)$ is the Hubble parameter, $\bar{\rho}$ is the mean matter density in physical units and $c$ the speed of light. 
\subsection{Projected separation}
\label{sec:Planeofsky}
Equation 7 from \citetalias{yang2005MNRAShalobasedgalaxygroup} describes $\Sigma_{\rm NFW}$ as a function of projected distance, $R_\perp$, as:
\begin{equation}
\label{eq:SigmaNFW}
    \Sigma_{\rm NFW}(R_\perp) = 2\, \bar{\rho}\, r_s\, \bar{\delta}\, f\!\left(\frac{R_\perp}{r_s}\right),
\end{equation}
where $f(x)$ is given by:
\begin{equation}
    f(x) =
\begin{cases}
\dfrac{1}{3}, & x = 1 \\[2mm]
\dfrac{1}{x^2-1}\left[1 - \dfrac{1}{\sqrt{1-x^2}}\ln\!\left(\dfrac{1+\sqrt{1-x^2}}{x}\right)\right], & x < 1 \\[3mm]
\dfrac{1}{x^2-1}\left[1 - \dfrac{1}{\sqrt{x^2-1}}\arctan\!\left(\sqrt{x^2-1}\right)\right], & x > 1,
\end{cases}
\end{equation}
and $r_s$ is the scale radius, given as $r_s \equiv \frac{R_\Delta}{c_\Delta}$, where $R_{\Delta}$ is the halo radius given by the spherical overdensity relation: 
\begin{equation}
\label{eq:r_delta}
    R_{\Delta} = \left[\frac{3M_{h}}{4\pi \, \Delta\, \rho_{\rm crit}(z)\, \Omega_M(z)}\right]^{1/3} ,
\end{equation}
and $c_\Delta$ is the concentration ratio defined by a NFW halo. We set $\bar{\delta}$ as a combination of the concentration ratio and overdensity:

\begin{equation}
\label{eq:delta_bar}
    \bar{\delta} = \frac{\Delta\, c_\Delta^3}{3\mu(c_{\Delta})} ,
\end{equation}
where:
\begin{equation}
\label{eq:u_x}
\mu(x) \equiv \ln(1+x) - \frac{x}{1+x}.
\end{equation}

The concentration ratio is a key assumption of halo-finders. Halo finders avoid joint estimation of halo concentration and halo membership, given the degeneracy between the concentration ratio and the probability threshold used for assigning group membership. As such, we assume the concentration ratio of \citet{diemer2019Aaccuratephysicalmodel}, due to the improvements in modelling the $c_{\Delta}-M_{h}$ relation over previous studies, particularly in the low mass regime. We use the python implementation in \texttt{COLOSSUS} \citep{diemer2018ACOLOSSUSPythonToolkit}, to generate our relations, assuming the same Planck 15 cosmology as before \citep{collaboration2016APlanck2015results}. 
We note that the concentration ratio we use is for dark matter only; satellite galaxies typically do not closely trace the density profile suggested by dark matter only simulations due to dynamical friction and tidal stripping/disruption \citep{nagai2005AJRadialDistributionGalaxies}. We also choose to keep the satellite concentration equal to the dark matter concentration as concentration variation has been shown to be luminosity dependent, with low stellar mass galaxies having a ratio roughly consistent with NFW \citep{dicintio2014MNRASdependencedarkmatter}. As is shown later, this groupfinder is less sensitive to underestimation of the required $P_M$ threshold than to overestimation, which motivates this assumption. 

\subsection{Line of sight}
\label{sec:LOS}
To construct the LoS term $p(\beta, \Delta z, z, M_h)$, we again quote \citetalias{yang2005MNRAShalobasedgalaxygroup} to express it in the form:

\begin{equation}
    p(\beta, \Delta z, z, M_h) = \frac{c}{\sqrt{2\pi\beta^2\sigma_{\rm LoS}^2}}\exp\!\left[-\frac{(c\,\Delta z)^2}{2(1+z)^2\beta^2\sigma_{\rm LoS}^2}\right] ,
\end{equation}
where $\sigma_{\rm LoS}$ is the 1d velocity dispersion expected for a group of a given mass and concentration. To calculate the velocity dispersion we adopt the formulation of \citet{lokas2001MNotRASPropertiessphericalgalaxies} who solve the Jeans equation in the case of a NFW halo. Specifically, we choose the case of spherical symmetry/no anisotropy:
\begin{align}
\sigma_r^{2}(x) ={}& \frac{G M_{h}}{2\, r_{\rm s}\, \mu(c)}\,
x\,(1+x)^{2}
\bigg[
\pi^{2} - \ln x - \frac{1}{x} - \frac{1}{(1+x)^{2}} - \frac{6}{1+x}
\nonumber \\
& + \left(1 + \frac{1}{x^{2}} - \frac{4}{x} - \frac{2}{1+x}\right)\ln(1+x)
+ 3\ln^{2}(1+x) + 6\,{\rm Li}_{2}(-x)
\bigg],
\end{align}
Where ${\rm Li}_{2}$ is the standard dilogarithm. This is then transformed into a LoS velocity dispersion using the following equation:
\begin{equation}
\label{eq:lm_sig}
\sigma_{\rm LoS}^{2}
= \frac{1}{\mu(c)} \int_{0}^{c} \sigma_r^{2}(x)\,\frac{x}{(1+x)^{2}}\,{\rm d}x .
\end{equation}

\begin{figure}
    \centering
    \includegraphics[width=\columnwidth]{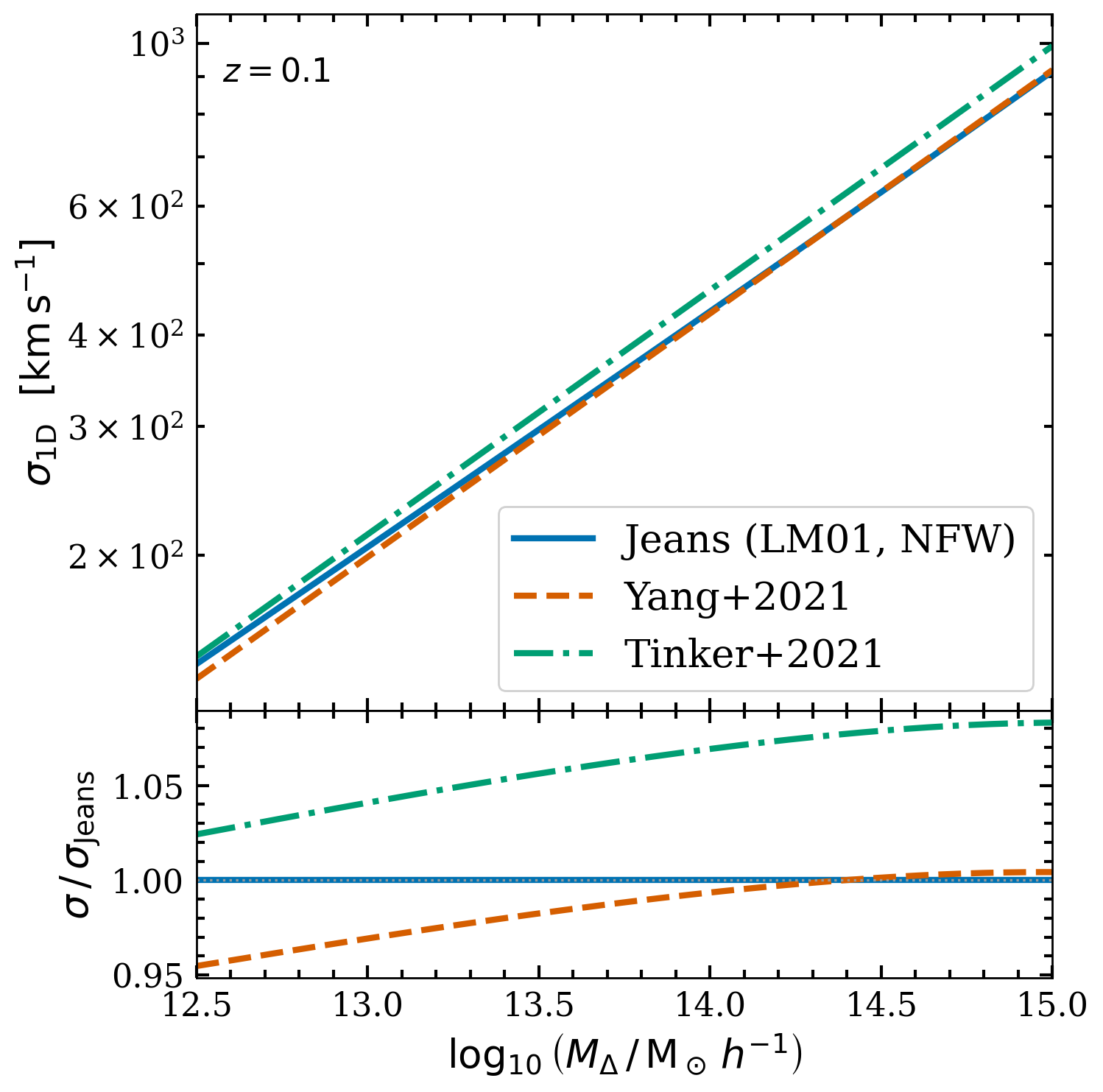}
    \caption{A comparison of the 1d velocity dispersions of key halo-finders and this work. Kelpie uses the LM01, NFW prescription outlined in equation \ref{eq:lm_sig}, whereas \citet{yangExtendedHalobasedGroup2021} specifies a relation from a simulation, and \citet{tinker2020SelfCalibratingHaloBasedGalaxy} derives a velocity dispersion from the virial theorem.}
    \label{plot:sigma_comps}
\end{figure}

In Figure \ref{plot:sigma_comps} we plot this velocity dispersion against those of major halo-finders and find close agreement, consistent within 10\% of one another. The variations between velocity dispersions are not significant enough to make a meaningful difference on the resulting groups, and we only favour the \citet{lokas2001MNotRASPropertiessphericalgalaxies} version as the longer computation is done very infrequently.

A difference between Kelpie and canonical \citetalias{yang2005MNRAShalobasedgalaxygroup} halo-finders is the addition of the extra $\beta$ factor, which we set to act as a modifier on the effective velocity dispersion;
\begin{equation}
\label{eq:beta}
\sigma_{\rm eff} = \beta \sigma_{\rm LoS}.
\end{equation}
We find that adding this additional degree of freedom markedly improves performance. This term allows us to compensate for the average additional velocity offset of an observationally derived group centre and candidate member, anisotropic effects, and allows more flexible group merging in early iterations of the groupfinder. More broadly, it also allows us to tune the relative confidences implied by separation in the LoS and projected separations. Other formulations of this were attempted, including replacing the Gaussian LoS kernel with a Student's-t distribution with varying degrees of freedom, however the $\beta$ version proved more successful in testing. This formulation balancing LoS and plane of sky linking is common in FoF based methods, as shown in Section \ref{sec:nessie}.

\subsection{Completeness}
We introduce a factor to compensate for local spectroscopic incompleteness in the survey. This compensation factor is formed in a similar manner to that of Nessie, targeting the same issues of spectroscopic incompleteness, where spectroscopic targets do not have a secure redshift;
\begin{equation}
\label{eq:completeness}
    P_M^{\rm (weighted)} = \frac{P_M}{{c_i}^{\,\gamma}}.
\end{equation}
We weight $P_{M}$ by $c_i$, local completeness, to an exponent $\gamma$. Local completeness we define as the fraction of galaxies that have a secure redshift that lie within the angle that corresponds to a projected distance of 1 Mpc $h^{-1}$ from a given galaxy. We fix $\gamma = \frac{1}{3}$, consistent with Nessie, as we find it broadly insensitive to the limited incompleteness expected in GAMA and WAVES. Lambert et al (in prep.) will study the effects completeness due to masking, realistic fibre assignments, and mistaken selections on Kelpie and Nessie groups for a mock WAVES survey in future. 

\subsection{Halo mass assignment}
\label{sec:kelpie_halomass}
In our construction of $P_M(\beta, \theta, z, \Delta z, M_{h})$ we have an explicit dependence on the host halo mass. Assigning halo masses to galaxy groups is non-trivial and there is a large scatter associated with well-known methods \citep{old2015MNRASGalaxyClusterMass}. Ideally, we want to use a tracer that is empirically informed, that we can use to simplify canonical halo-finding methods to allow us to integrate with a FoF approach. As we are relying on a halo mass scaling relationship in this algorithm, we would be able to use any tracer to assign halo masses. However, given the intended application to WAVES, scaling such as the H${\rm I}$-Halo mass scaling relation \citep{dev2023MNRASGalaxyMassAssembly} or X-ray luminosity halo mass scaling relation \citep{lovisari2015AScalingpropertiescomplete} are not investigated, as such data are not available throughout the WAVES footprint at the depth needed for group sized systems. Weak lensing is preferable in that mass is measured directly from the gravitational shear of background sources rather than from a baryonic tracer. It is nevertheless unsuitable here, since there is insufficient signal-to-noise to constrain the masses of individual groups; the analysis must instead be performed in stacked bins \citep{viola2015MNRASDarkmatterhalo, han2015MNRASGalaxyMassAssembly, ranaSubaruHSCWeak2022, li2025AWeaklensingconstraints}. Dynamical mass estimation, which has been the workhorse of much of the analysis done with GAMA \citep{robotham2011MNRASGalaxyMassAssembly}, is unsuitable in our application too, since you require an initial choice of groups. In preliminary testing we found iterative methods based on a dynamical mass estimation to be very sensitive to the choice of initial assumptions. 

Canonical halo-finders all use abundance matching to assign masses \citep{yang2005MNRAShalobasedgalaxygroup, tinker2020SelfCalibratingHaloBasedGalaxy}, which we avoid due to the following:
\begin{itemize}
    \item \textbf{Circularity:} One of the main uses of a group catalogue is the measurement of the halo mass function. Assuming a HMF from a set cosmology from the outset will very likely mean recovering that same HMF from the groups that are found. 
    \item \textbf{Consistency:} Rank ordering of halo masses is a global operation, meaning all the groups and galaxies in a selection affect the halo masses assigned to an individual halo. This means there is a dependence on survey area, depth, completeness, and the selection function. The same halo may not be given the same mass twice, depending on the parent sample.
    \item \textbf{Cosmic Variance:} In our application to GAMA, the comparatively small volume compared to the SDSS and 2dFGRS volumes of previous finders means cosmic variance is a significant consideration \citep{driver2010MNRASQuantifyingcosmicvariance}. This means assuming a simple global HMF will not adequately describe the sample. 
\end{itemize}

This leaves us with a choice between a luminosity to halo mass relation or stellar mass to halo mass relation. Despite the evidence that the LHMR correlates more tightly than the SHMR in weak lensing studies on stacked galaxy groups \citep{han2015MNRASGalaxyMassAssembly}, we opt for the SHMR. We make this decision for these reasons:

\begin{itemize}
    \item \textbf{No empirically measured $Z$-band LHMR exists:} This groupfinder is designed with application for WAVES in mind, and with no published LHMR for the selection band of WAVES, $Z_{\rm VISTA}$, it is beyond the scope of this work to derive one.
    \item \textbf{Enhanced flexibility between applications:} Designing this groupfinder using the SHMR makes it straightforward to transfer between different simulated and observed datasets, which do not need to share a photometric system. LHMRs are tied to the band in which they are measured.
    \item \textbf{There is limited sensitivity:} As we will show in Section \ref{sec:mock_application}, the exact form and normalisation of the SHMR is not an assumption we are particularly sensitive to.
    \item \textbf{Less star forming/quiescent bias in halo mass assignment:} In abundance matching studies, such as Figure 12 of \citet{tinkerSelfCalibratingHaloBasedGroup2021}, the SHMR shows noticeably less discrepancy for star forming vs quenched central galaxies than the LHMR for halos above $~10^{12}\,M_{\odot} h^{-1}$. Below this range, the relation flips, however the SHMR we assume is unconstrained in that mass range in any case.
\end{itemize}

In practice we must assume a form of the SHMR. To begin, we outline the construction of a group stellar mass $M_*^{\rm group}$:
\begin{equation}
M_*^{\rm group} = f_{\rm corr}(z)\sum_{i}{M_{*i}}.
\label{eq:group_sm}
\end{equation}
This is the total stellar mass of each group, summing $M_*$ over group members $i$, multiplied by a correction factor $f_{\rm corr}$ that scales with redshift, to correct for missing lower stellar mass members that fall out of the flux limit of a survey at higher redshift. This correction factor is defined as a ratio of mass weighted integrals of the stellar mass function: 
\begin{equation}
f_{\rm corr}(z) = \frac{\displaystyle\int_{0}^{\infty} M_\star\,\phi(M_\star)\, dM_\star}
{\displaystyle\int_{M_{\star,\rm lim}(z)}^{\infty} M_\star\,\phi(M_\star)\, dM_\star}
\label{eq:smf_correction}
\end{equation}
We integrate over the stellar mass function from \citet{driver2022MNRASGalaxyMassAssembly}, taking in practice the upper integral limit to be $10^{13}M_*/M_{\odot}h^{-1}$. The lower integral limit for the denominator is set to the minimum observed galaxy stellar mass at a given redshift of the galaxy survey, $M_{\star,\rm lim}(z)$. We approximate this by interpolating along the line set by the lowest 5th percentile of galaxy stellar masses in 25 equally spaced redshift bins. We note that for the redshift range of this application $f_{\rm corr}$ differs by only a few percent from unity.

For the SHMR, we adopt an empirical relation from \citet{li2025AWeaklensingconstraints}, that has been calibrated from stacked GAMA \citetalias{robotham2011MNRASGalaxyMassAssembly} galaxy group and the weak lensing of background galaxies, with simulation informed scatter from the FLAMINGO and TNG \citep{nelson2018MNRASFirstresultsIllustrisTNG} simulations. The galaxy stellar masses were those of \citet{taylor2011MNRASGalaxyMassAssembly}, which show an offset of 0.06 dex from the \texttt{ProSpect} stellar masses used in our GAMA data selection \citep{robotham2020MNRASProSpectgeneratingspectral}. From \citet{li2025AWeaklensingconstraints}:
\begin{equation}
\label{eq:li_shmr}
\begin{split}
    \log_{10}\!\left(\frac{M_h}{h^{-1}M_\odot}\right) = {}& 14.15 + \log_{10}\!\left(\frac{h}{0.7}\right) \\
    & + \frac{1}{\epsilon}\left[\log_{10}\!\left(\frac{M_\star}{h^{-1}M_\odot}\right) - 11.8 - \log_{10}C\right].
\end{split}
\end{equation}
We adopt fiducial values of $\epsilon = 1.04$, $C = 2.72$ from the original work. 
\begin{figure}
    \centering
    \includegraphics[width=\columnwidth]{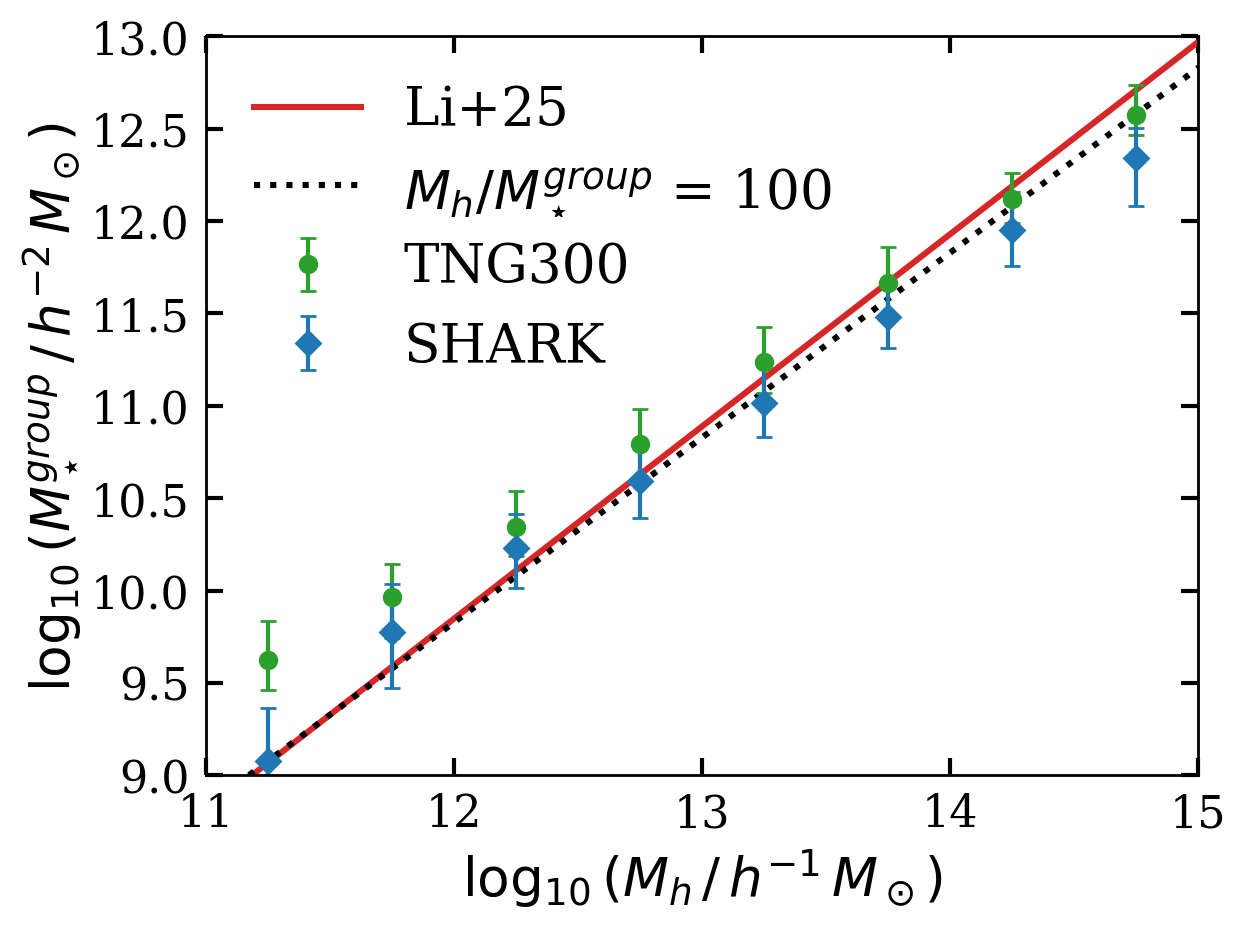}
    \caption{Comparison of stellar-to-halo mass relation of groups, showing the fit of \citet{li2025AWeaklensingconstraints}, alongside a fixed stellar mass to halo mass ratio of 100. Also shown is the median group stellar mass in bins of halo mass, for our samples drawn from the Shark and TNG300 mocks. Error bars on the points represent the $16^{\rm th}$ and $84^{\rm th}$ percentiles in these bins.}
    \label{plot:shmrs}
\end{figure}
\citet{li2025AWeaklensingconstraints} find good agreement between their measurement of the SHMR with IllustrisTNG and FLAMINGO, especially at masses above $10^{13.5}M_{\odot}h^{-1}$, but some tension at lower halo masses. We show the \citet{li2025AWeaklensingconstraints} SHMR alongside the average SHMR from our mock samples in Figure \ref{plot:shmrs}. Also presented is a SHMR of a fixed halo mass to stellar mass ratio ($M_h/M_*^{\rm group}$) of 100. This ratio is varied to demonstrate the insensitivity of the model in Section \ref{sec:mock_application}, but in the final application we stick with the SHMR of \citet{li2025AWeaklensingconstraints} as it is empirically derived. We acknowledge some minor mutual dependency with the TNG300 mock, since the group stellar mass scatter in its halo model was informed by trends in several hydrodynamical and semi-analytic simulations, including IllustrisTNG. This has little effect on the relation however, as the data do not constrain the scatter trend and the constraints are consistent with the constant-scatter baseline.

\subsection{Group centre definition}
\label{sec:kelpie_groupcentre}
A group centre definition is required to evaluate distance metrics from candidate galaxy to group. Mis-centring is a common issue in halo-finders that most often use the brightest cluster galaxy (BCG) to define the group centre \citep{yang2005MNRAShalobasedgalaxygroup, tinker2020SelfCalibratingHaloBasedGalaxy}. It has been shown that the brightest galaxy is often not at the centre of a given halo, with the fraction of mis-centred halos increasing towards higher halo masses \citep{skibba2011MNRASArebrightesthalo}. In an effort to partially mitigate this effect, we adopt an iterative centre weighted methodology from \citetalias{robotham2011MNRASGalaxyMassAssembly}, although in this work we use galaxy stellar masses rather than flux. The process for centre selection is outlined in Algorithm \ref{alg:itercentre}.
\begin{algorithm}
\caption{Iterative stellar mass-weighted centre selection}
\label{alg:itercentre}
\begin{algorithmic}[1]
\Function{IterativeCentre}{$\{\mathrm{ra}_j,\mathrm{dec}_j,\mathrm{mag}_j\}_{j=1}^{n}$}
    \If{$n \le 1$}
        \State \Return the single member (or $\varnothing$ if $n=0$)
    \EndIf
    \State $\hat{\mathbf{x}}_j \gets$ unit vector on the sky for each member $j$
    \State $f_j \gets$ stellar mass corresponding to $\mathrm{member}_j$
    \State $\mathcal{A} \gets \{1,\dots,n\}$ \Comment{alive set}

    \While{$|\mathcal{A}| > 2$}
        \State $\mathbf{c} \gets \dfrac{\sum_{j\in\mathcal{A}} f_j\, \hat{\mathbf{x}}_j}{\sum_{j\in\mathcal{A}} f_j}$ \Comment{stellar mass-weighted centroid}
        \State $k \gets \displaystyle\arg\max_{j\in\mathcal{A}} \lVert \hat{\mathbf{x}}_j - \mathbf{c} \rVert$ \Comment{most distant surviving member}
        \State $\mathcal{A} \gets \mathcal{A} \setminus \{k\}$ \Comment{remove it}
    \EndWhile

    \State \Return $\displaystyle\arg\max_{j\in\mathcal{A}} f_j$ \Comment{Most massive of the $\le 2$ survivors}
\EndFunction
\end{algorithmic}
\end{algorithm}
In \citetalias{robotham2011MNRASGalaxyMassAssembly}  the iterative centre method recovered the true halo centre in mocks 90\% of the time, compared to roughly 70\% for the BCG and only 20\% for the centre-of-light method. We implemented both a BCG and iterative centre method during testing, and found the iterative centre also improves overall groupfinder performance, albeit marginally. We are however unable to quantify the improvement in central galaxy designation, as central/satellite designations were lost in the redefining of Shark group properties outlined in Section \ref{sec:Shark}. 

\subsection{Implementation and optimisations}
\label{sec:keplie_optimisation}

The motivating principle for this groupfinder was to release an open source, \texttt{Python} implementation that is fast and customisable by the community. 
To reduce the run time we rely on three different methods; grid interpolation, KD-trees and parallelisation. To implement the grid interpolation, rather than calculating the full $P_M$ for each individual galaxy and group, we tabulate $r_{s,g}$, $\bar\delta_g$, $\sigma^2_{{\rm eff},g}$, $R_{200,g}$ and $r_{{\rm ball},g}$ on a grid of 50 redshifts, evenly spaced between the lowest and highest redshifts in the dataset, and 100 halo masses $M_h$, logarithmically spaced between $10^{10}$ and $10^{16}\,M_{\odot}h^{-1}$. Group properties used in the generation of $P_M$ are then interpolated from these grids, once per iteration for each group. 

KD-trees are used to efficiently search for potential group membership. We decompose the galaxy catalogue down into 3d Cartesian space, and query spheres around the group centres with radii generated from the group mass. We build in search components from both perpendicular and parallel to the line of sight to avoid missing potential group members from our initial search. The aim is to identify an over sample from these searches, meaning we keep all potential group members but reduce the number of expensive $P_M$ check that need to be performed. These search radii are defined as
\begin{equation}
\label{eq:kde_search}
    \begin{aligned}
R_\perp^{\rm search} &= \eta_R\, R_{\Delta}\,(1+z), \\
d_{\rm LoS}^{\rm search} &= n_\sigma \frac{\sqrt{\sigma_{\rm effective}^2}\,(1+z)}{H(z)}, \\
r_{\rm ball} &= \sqrt{\left(R_\perp^{\rm search}\right)^2 + \left(d_{\rm LoS}^{\rm search}\right)^2},
\end{aligned}
\end{equation}
where $R_\perp^{\rm search}$, $d_{\rm LoS}^{\rm search}$ are the search radii perpendicular and parallel to the line of sight respectively, and  $r_{\rm ball}$ is the final radius query length. We choose $n_\sigma = 5, n_R = 3$ for our implementation, as it is the minimum value that returns stable groups.  

Finally we parallelise the code, using the native parallelism within \texttt{numba}. We parallelise the evaluation of $P_M$ across groups, taking care to maintain the mass ordered membership assignments outlined in the next section. Additionally, it is worth mentioning that as we assign group masses from a linear function and not via abundance matching, groups that do not change in membership from the previous iteration do not have their masses updated, and so can be left out from the computation in each iteration, which greatly speeds up later iterations of the groupfinder. 

\subsection{Membership updates}
\label{sec:implementation}
\begin{figure}
    \centering
    \includegraphics[width=\columnwidth]{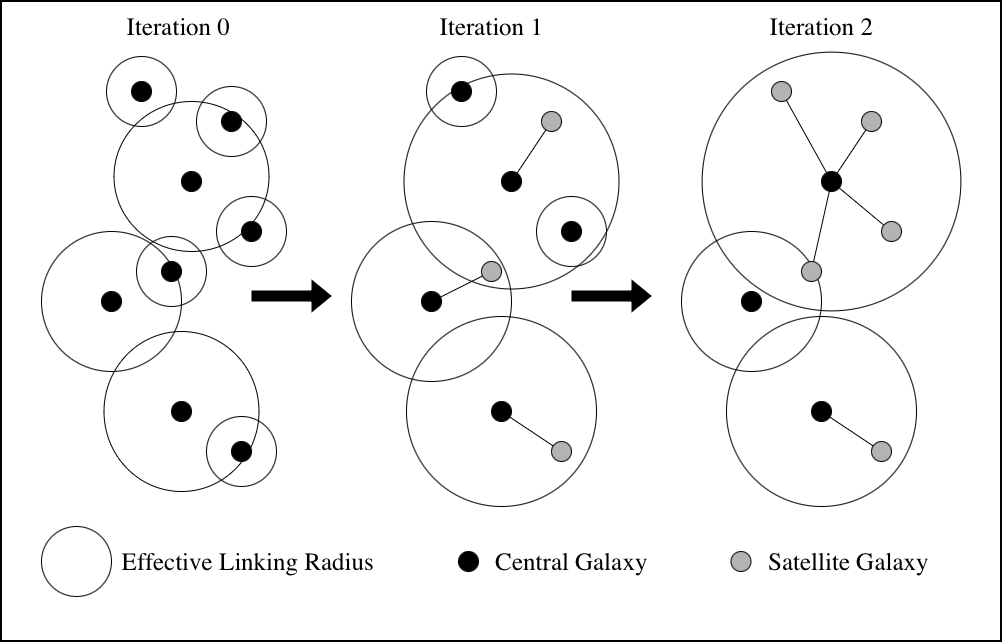}
    \caption{A representation of the Kelpie groupfinding process. Satellite galaxy are shown linked to their corresponding central galaxy. The process starts in iteration 0, where all galaxies are considered central in their own singleton groups. All groups have effective linking lengths from their group centre, given by the circle outlines, which for clarity we depict in Cartesian space in this figure. The change in linking length between each iteration is not to scale, but representative. The algorithm then proceeds to add satellites to groups iteratively based on these effected linking length condition given by the $P_M$ thresholding, until the group allocations have converged.}
    \label{plot:algo_steps}
\end{figure}

We now describe the algorithm that Kelpie uses to assign membership. This implementation is closer to \cite{tinker2011AreHaloGalaxy} rather than \citetalias{yang2005MNRAShalobasedgalaxygroup}. In summary, we precompute properties for each group, evaluate the probabilities of membership defined by $P_M$ for each group-candidate galaxy pair, assign if above the tunable threshold, iterating until convergence. A representation of this whole process is shown in Figure \ref{plot:algo_steps}. Explicitly, the algorithm proceeds in the following way:

\begin{enumerate}
    \item Build a KD-tree of galaxies in Cartesian space, by transforming redshift into co-moving distance.
    \item Generate lookup tables for $r_{s}$, $\bar\delta$, $\sigma_{{\rm eff}}$, $R_{200}$, $r_{\rm ball}$, from Equations \ref{eq:r_delta}, \ref{eq:delta_bar}, \ref{eq:beta}, and \ref{eq:kde_search}.
    \item Assign each galaxy as the centre of its own group. The iterative group membership updating process now starts. 
    \item Calculate the group stellar mass, using Equations \ref{eq:group_sm} and \ref{eq:smf_correction}.
    \item Assign halo masses to all groups using the \citet{li2025AWeaklensingconstraints} SHMR (Equation \ref{eq:li_shmr}.
    \item Compute group properties $r_{s}$, $\bar\delta$, $\sigma_{{\rm eff}}$, $R_{200}$, $r_{\rm ball}$ for all groups, from the lookup tables generated earlier.
    \item Sort groups in descending halo mass order. 
    \item For each group in order, query the KD-tree for candidate galaxies within a given distance $r_{\rm ball}$.
    \item Evaluate $P_M$ for each candidate galaxy to candidate group. Assign galaxy as satellite to group if within the $P_M$ threshold. In Algorithm \ref{alg:groupfinder} we show this process, formally describing the edge cases.
    \item Find the central galaxy of each group, using the iterative centre method outlined in Section \ref{sec:kelpie_groupcentre}
    \item Iterate from (iv) until the group memberships have converged. In general this takes $\sim 5-8$ iterations.
\end{enumerate}

\begin{algorithm}
\caption{Kelpie group membership update}
\label{alg:groupfinder}
\begin{algorithmic}[1]
\State Precompute $r_{s,g}, \bar\delta_g, \sigma^2_{\rm effective,\,g}, R_{200,g}, r_{\rm ball,g}$ for all groups, $g \in G$.
\State Sort groups $G$ by halo mass $M_{h,g}$, descending

\For{each group $g \in G$}
    \State $c \gets$ central galaxy of $g$
    \If{$c$ does not exist \textbf{or} $c$ is already a satellite}
        \State \textbf{continue to next }g \textbf{in} G
    \EndIf

    \State $\mathcal{N} \gets$ galaxies within $r_{{\rm ball},g}$ of $g$ \Comment{KD-tree query}
    \If{$\mathcal{N} = \varnothing$}
        \State \textbf{continue to next }g \textbf{in} G
    \EndIf

    \ForAll{$j \in \mathcal{N}$}
        \State $P_{M,j} \gets$ membership probability of $j$ in $g$
        \State $T_j \gets$ Set tunable threshold $j$
    \EndFor

    \ForAll{$j \in \mathcal{N}$}
        \If{$j$ belongs to a more massive (or equal-mass central) group}
            \State \textbf{continue to next }g \textbf{in} G
        \EndIf
        \If{$P_{M,j} > T_j$}
            \State assign $j$ to group $g$ as a satellite
        \EndIf
    \EndFor
\EndFor
\end{algorithmic}
\end{algorithm}

\section{Nessie}
\label{sec:nessie}
In order to compare the performance of Kelpie, we choose a baseline groupfinder to benchmark against. We select Nessie, the \texttt{Rust} based FoF groupfinder \citep{lambert2025NessieRustPoweredFast}. Nessie is the successor to \citet{robotham2011MNRASGalaxyMassAssembly}. It adopts the same underlying framework defining linking lengths, however values have been fixed in cases where the parameters were shown to be insensitive during the tuning to the original GALFORM mock catalogues for GAMA. In brief, linking lengths along the plane of the sky $D_i$ and the LoS $V_i$ are defined as the following equations, respectively: 
\begin{equation}
D_i = b_0 \left[ \frac{1}{\bar\rho(z_i)c_i} \right]^{1/3}, \qquad
V_i = R_0 D_i,
\end{equation}
where $b_0$, $R_0$ are tunable free parameters, and $\bar\rho(z_i)$ is the average local density implied by the redshift number density $n(z)$. $c_i$ is the local incompleteness, defined the same as in Equation \ref{eq:completeness}. 

We tune Nessie on the same selections as Kelpie. We also run Nessie on GAMA, using the same underlying dataset for a fair comparison. 

To run Nessie, we need to specify a density function. We use the default inbuilt density KDE model fit to GAMA/Shark/TNG300 sample redshifts to model the underlying $n(z)$.

\subsection{Dynamical mass estimation}
\label{sec:nessie_dynmass}
As a comparison for our halo mass estimates, we also adopt the same framework as \citetalias{robotham2011MNRASGalaxyMassAssembly}  for deriving a dynamical mass alongside our SHMR estimate. We first define the galaxy velocity dispersion estimator $\sigma_{\rm gap}$ as that of \citet{beers1990AJMeasureslocationscale}:
\begin{equation}
    \sigma_{\rm gap} = \frac{\sqrt{\pi}}{N(N-1)} \sum_{i=1}^{N-1} w_i\, g_i,
    \label{eq:gapper}
\end{equation}
with the weights $w_i$ and velocity gap $g_i$ defined as
\begin{equation}
    g_i = |v_{i+1} - v_i|, \qquad i = 1, \dots, N-1, \qquad w_i = i\,(N-i),
    \label{eq:gaps}
\end{equation}
where $v$ is the LoS velocity of a galaxy. This formula is then combined with $\sigma_{\rm err}$ to correct for errors, where $\sigma_{\rm err}$ is the sum in quadrature of all the velocity errors on a given galaxy's redshift. We assume a standard value of 50 km/s for all galaxies, in keeping with the large majority of errors on GAMA \citep{robotham2011MNRASGalaxyMassAssembly}. When using dynamical masses, it is important to select on groups that have 5 or more members, as in \citet{driverEmpiricalMeasurementHalo2022} it is shown that the dynamical mass estimator performs poorly below this limit. The observed group velocity dispersion is given by

\begin{equation}
    \sigma_{\rm obs} =
        \sqrt{\dfrac{N}{N-1}\,\sigma_{\rm gap}^2 - \sigma_{\rm err}^2}. 
    \label{eq:sigma_corrected}
\end{equation}
In the unlikely case where $\sigma_{\rm err}$ dominates, we cap the observed group velocity dispersion $\sigma_{\rm obs}$ to 0. To find $R_{50}$, the radius of a group in projected separation, we simply take the interpolated 50th percentile of the sorted distances, again in line with \citetalias{robotham2011MNRASGalaxyMassAssembly}. The dynamical mass estimator is then given as 
\begin{equation}
    \log_{10}\!\left(\frac{M_{\rm FoF}}{h^{-1}\,{\rm M}_\odot}\right)
    = \log_{10}\!\left( A \cdot \frac{R_{50}\, \sigma_{\rm obs}^2}{G} \right),
    \label{eq:dynmass_log}
\end{equation}
where $G$ is the gravitational constant, and fix the free parameter $A = 10.0$.  
\subsection{Tuning}
\label{sec:tuning}
Tuning is performed through the same method for both Kelpie and Nessie. We adopt the bijective matching cost function defined in \citet{robotham2011MNRASGalaxyMassAssembly}. The \citetalias{robotham2011MNRASGalaxyMassAssembly} framework, which we reproduce below, is designed to give equal weight to group finding efficiency and purity. Efficiency measures completeness, in that every fiducial galaxy group is found by the groupfinder, and also spuriousness, in that groups found by a groupfinder have a counterpart in the fiducial catalogue. Purity, that each fiducial group contains the same members as found by the groupfinder, is also measured bidirectionally. To construct this cost function, we start by defining the efficiency of the groupfinder predictions and the fiducial (mock) dataset in both directions, such that the predictions are weighted against the mocks and vice versa:
\begin{align}
\label{eq:eff}
E_{\text{Pred}} = \frac{N_g^{\text{bij}}}{N_g^{\text{Pred}}}, \qquad
E_{\text{Fid}} = \frac{N_g^{\text{bij}}}{N_g^{\text{Fid}}},
\end{align}
where $E_{\text{Pred}}$ and $E_{\text{Fid}}$ give the predicted and fiducial efficiency, respectively. $N_g^{\text{Pred}}$, $N_g^{\text{Fid}}$ are the total number of predicted and fiducial groups respectively. $N_g^{\text{bij}}$ is the number of bijectively matched groups, which are defined as two groups that share more than half their members. 

These efficiency metrics are combined into a global statistic, $E_{\text{tot}}$, which is simply the product of the two: 
\begin{equation}
E_{\text{tot}} = E_{\text{Pred}} E_{\text{Fid}}
\end{equation}
Purity is given by the equations:
\begin{align}
\label{eq:purity}
Q_{\text{Pred}} = \frac{\sum_{i=1}^{N_g^{\text{Pred}}} P_{\text{Pred}}[i]\, N_m^{\text{Pred}}[i]}{\sum N_m^{\text{Pred}}}, \quad
Q_{\text{Fid}} = \frac{\sum_{i=1}^{N_g^{\text{Fid}}} P_{\text{Fid}}[i]\, N_m^{\text{Fid}}[i]}{\sum N_m^{\text{Fid}}},
\end{align}
where $Q_{\text{Pred}}$, $Q_{\text{Fid}}$ are the purity metrics for the predicted and fiducial groups respectively, $N_m^{\text{Pred}}$ and $N_m^{\text{Fid}}$ are the number of galaxies in a predicted and fiducial group, and $P_{\text{Pred}}$, $P_{\text{Fid}}$ the purity products of the best matching predicted and fiducial group. 

Again, these two purities are combined into a global metric $Q_{\text{tot}}$, defined as their product: 
\begin{equation}
Q_{\text{tot}} = Q_{\text{Pred}} Q_{\text{Fid}}.
\end{equation}
Finally, the product of the efficiency and purity is taken and defined as our final cost function, $S_{\text{tot}}$: 
\begin{equation}
S_{\text{tot}} = E_{\text{tot}} Q_{\text{tot}}.
\end{equation}
This is the metric we maximise during our tuning, and can take values between 0 and 1. When reporting overall bijective matching statistics, we do so as $S_{tot}^{1/4}$ as this translates the quantity into a metric that scales linearly. We take a similar approach with $Q_{\rm tot}^{1/2}$ and $E_{\rm tot}^{1/2}$.

Following the \citetalias{robotham2011MNRASGalaxyMassAssembly}  paper, we perform the optimisation for groups with $N_{g} \ge 5$. Nessie's python implementation uses a Nelder-Mead optimisation to maximise the $S_{\rm tot}$ quantity. Kelpie also adopts a similar maximiser over the two free parameters $\alpha$, $\beta$. We only optimise to two significant figures in the case of Kelpie, as there is not sufficient sensitivity given the mock size to increase precision. In any case, this precision is not warranted given the accuracy with which any mock catalogue reproduces a real dataset.

\section{Comparison to Mock Catalogues}
\label{sec:mock_application}
This section describes and evaluates the performance of Kelpie and Nessie on the Shark and TNG300 mock catalogues. We describe the tuning and results of the bijective matching metrics, with a focus on spurious groups, and then go on to discuss the sensitivity of Kelpie to the SHMR. Finally we look at matching individual groups in the mock catalogues, and the mass estimator differences. 

First, we show the results of the tuning to the Shark mocks in Table \ref{tab:groupfinders}. In this table we show the bijective matching scores of the groupfinders when tuned on Shark, where the optimal free parameters were found to be $\alpha=6.3, \beta=2.0$ for Kelpie and $b_0=0.052, R_0=31$ for Nessie. These optimal values fixed in the application to TNG300, for which bijective matching scores are also shown in Table \ref{tab:groupfinders}.

\begin{figure}
    \centering
    \includegraphics[width=\columnwidth]{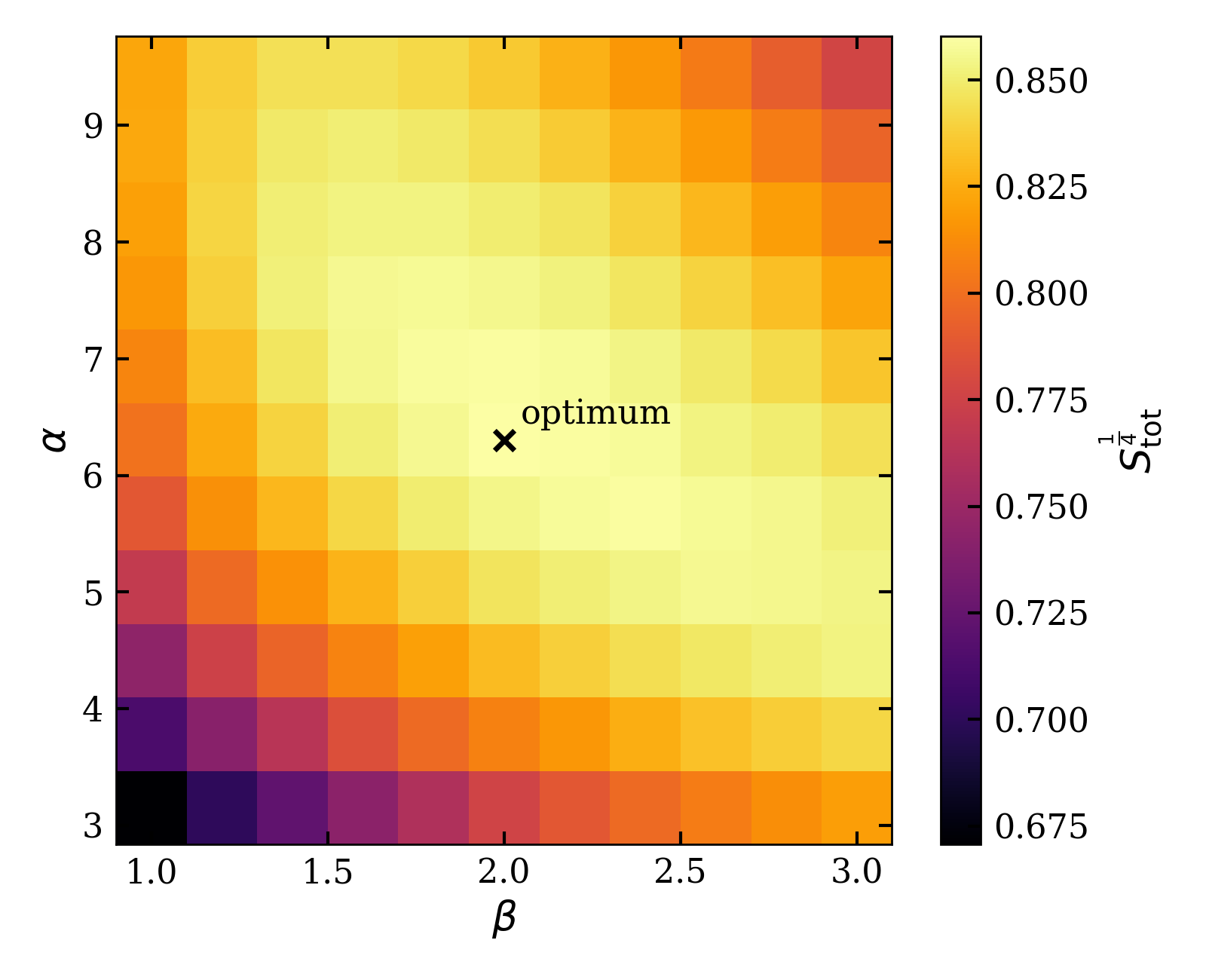}
    \caption{Heatmap of the bijective scoring metric $S_{\rm tot}^{1/4}$ for the Kelpie groupfinder trained against Shark groups. The free parameters $\alpha$ and $\beta$ are varied by 50\% of their optimal value, marked with the black cross in the centre of the plot.}
    \label{plot:s_tot_map_keplie}
\end{figure}
\begin{figure}
    \centering
    \includegraphics[width=\columnwidth]{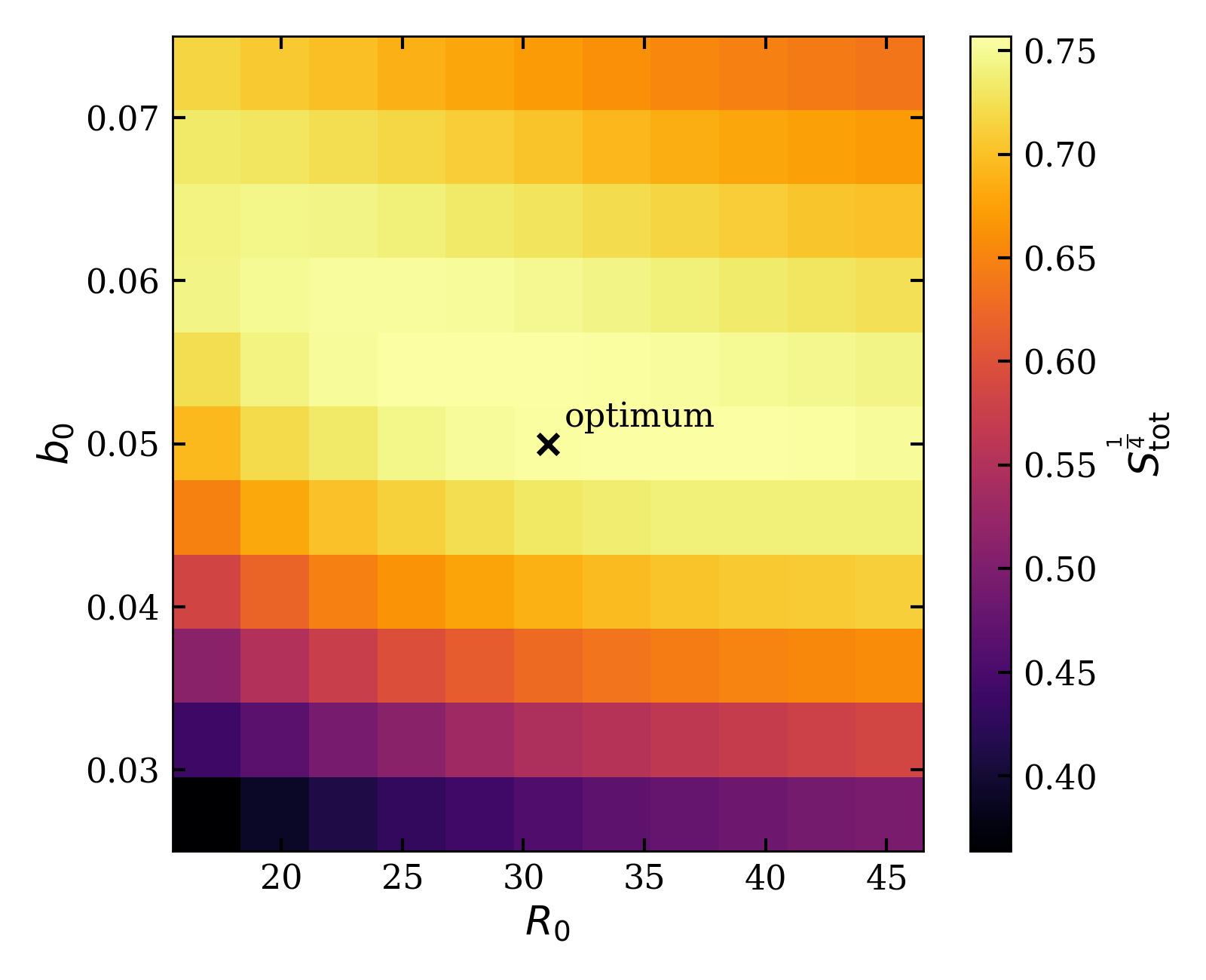}
    \caption{Heatmap of the bijective scoring metric $S_{\rm tot}^{1/4}$ for the Nessie groupfinder trained against Shark groups. The free parameters $R_0$ and $b_0$ are varied by 50\% of their optimal value, marked with the black cross in the centre of the plot.}
    \label{plot:s_tot_map_nessie}
\end{figure}

In Figure \ref{plot:s_tot_map_keplie} we show a heatmap of $S_{\rm tot}^{1/4}$ around the optimal free parameters found for Kelpie in the tuning. In Appendix \ref{ap:EQ_tuning} we show the same tuning heatmaps, but for the $E_{\rm tot}^{1/2}$ and $Q_{\rm tot}^{1/2}$ metrics. This plot shows the strong $\alpha$, $\beta$ degeneracy, as expected. The plot demonstrates the relative insensitivity of the final $S_{\rm tot}^{1/4}$ when the free parameters are altered by up to 50\% of their values. Most scores stay above an $S_{\rm tot}^{1/4}$ of 0.75, except in the extreme underestimation of both $\alpha$ and $\beta$, where the scores fall off more rapidly. 
We reproduce the same plot for Nessie in Figure \ref{plot:s_tot_map_nessie}, which shows similar trends: The scores are consistently high, especially in the case of the over estimation of linking lengths, however when they are significantly underestimated the $S_{\rm tot}^{1/4}$ falls off rapidly. Both groupfinders show this asymmetric sensitivity: if the linking lengths or membership thresholds are too conservative, sufficient grouping cannot occur, whereas if they are too loose the marginal extra grouping degrades efficiency and purity more slowly.

An interpretation of these feature is also a statement on the performance of the $S_{\rm tot}$ metric, as it can lead to a preference for over merging groups as the penalty for under merging is greater. This is due to $E_{\rm tot}$ and $Q_{\rm tot}$ containing penalties for missing groups, whereas only $Q_{\rm tot}$ penalises over merging, unless the over merging is very significant. 

\begin{table}
\centering
\caption{Bijective matching scores of the Kelpie and Nessie groupfinders on the Shark and TNG300 mock galaxy catalogues. Nessie and Kelpie were tuned against the Shark mocks, with optimal free parameters for Kelpie being $\alpha=6.3, \beta=2.0$ and Nessie being $b_0=0.052, R_0=31$. These free parameters were fixed in the application to TNG300.}
\label{tab:groupfinders}
\begin{tabular}{|c|c|c|c|c}
  \hline
  Mock & Groupfinder & $S_{tot}^{1/4}$ & $E_{tot}^{1/2}$ & $Q_{tot}^{1/2}$ \\
  \hline
  Shark & Kelpie & 0.86 & 0.89 & 0.83 \\
  Shark & Nessie & 0.76 & 0.77 & 0.75 \\
  \hline
  TNG300 & Kelpie & 0.83 & 0.85 & 0.81 \\
  TNG300 & Nessie & 0.75 & 0.76 & 0.75 \\
  \hline
\end{tabular}
\end{table}
Overall, both groupfinders show high levels of completeness and purity. On Shark, Kelpie shows a gain of 0.1 in the final $S_{\rm tot}^{1/4}$ score, relative to Nessie, when the minimum group size for consideration is 5 or greater. The improvement in score occurs both in completeness and purity, although completeness shows the larger gain of 0.12 $E_{\rm tot}^{1/2}$ over the 0.08 $Q_{\rm tot}^{1/2}$ gain in purity. In application to TNG300, these trends are maintained; Kelpie shows an increase of 0.09 in completeness, and 0.06 in purity, with a 0.08 overall improvement in $S_{tot}^{1/4}$.

\begin{figure}
    \centering
    \includegraphics[width=\columnwidth]{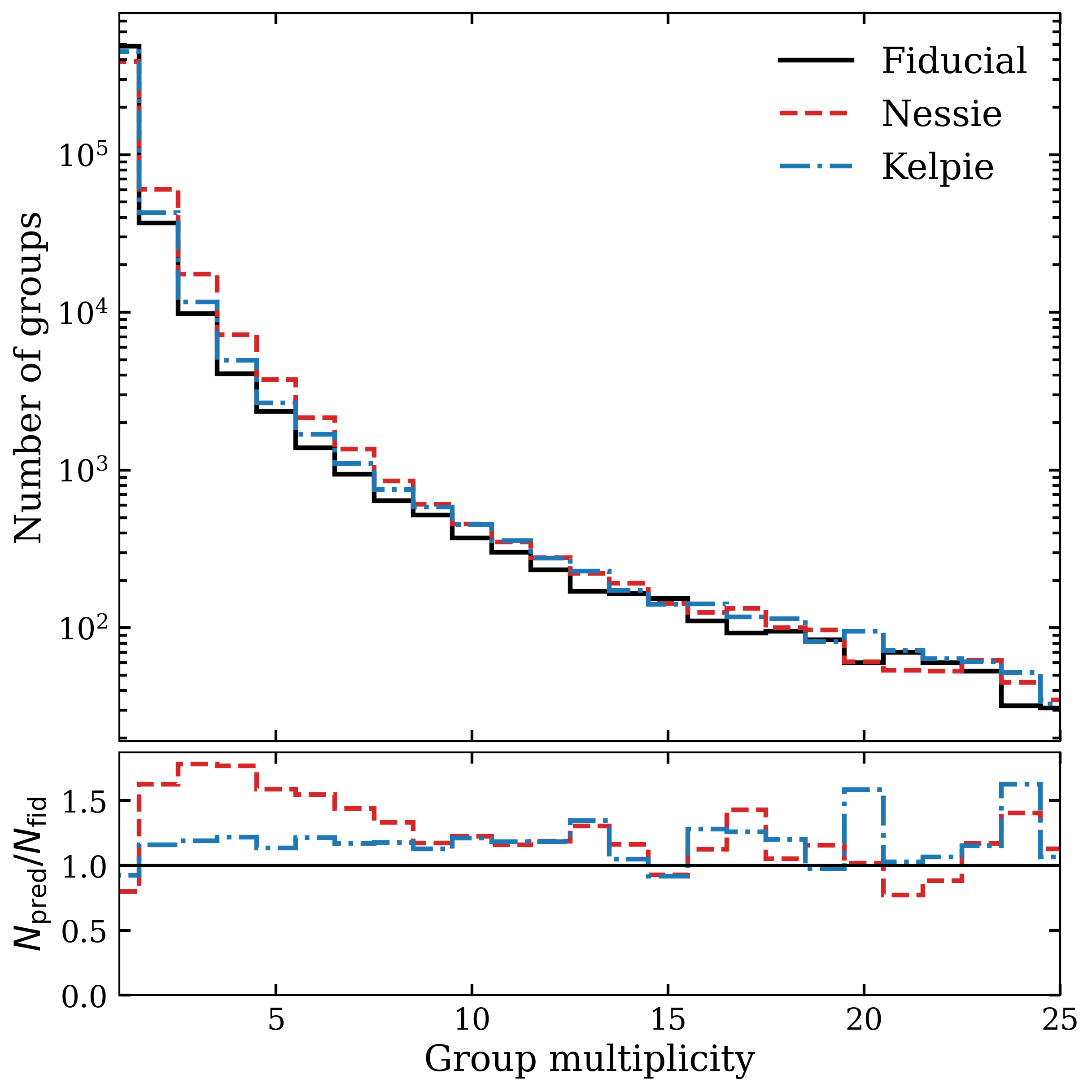}
    \caption{Comparison of galaxy group multiplicity between groups found in the Shark simulation lightcone. Nessie and Kelpie label the group multiplicities for the groups found by their respective groupfinders, while the fiducial groups are the 'ground truth', defined by those of the Shark simulation. The top panel shows the raw group counts in the mock, whereas the bottom panel gives the ratio of the predicted over the fiducial group multiplicity counts.}
    \label{plot:hist_shark}
\end{figure}

We show the total distribution in group multiplicity in Figure \ref{plot:hist_shark}, where we compare the number counts between Kelpie, Nessie and the fiducial groups in the Shark mock. For multiplicities below 15, both Kelpie and Nessie recover more groups than the fiducial catalogue, with the exception of singletons. Nessie recovers more groups than Kelpie below a multiplicity of 10, but the fewest singletons of the three. Above a multiplicity of 15, the distributions become dominated by noise due to the much smaller samples and trends are not as clear.

\begin{figure}
    \centering
    \includegraphics[width=\columnwidth]{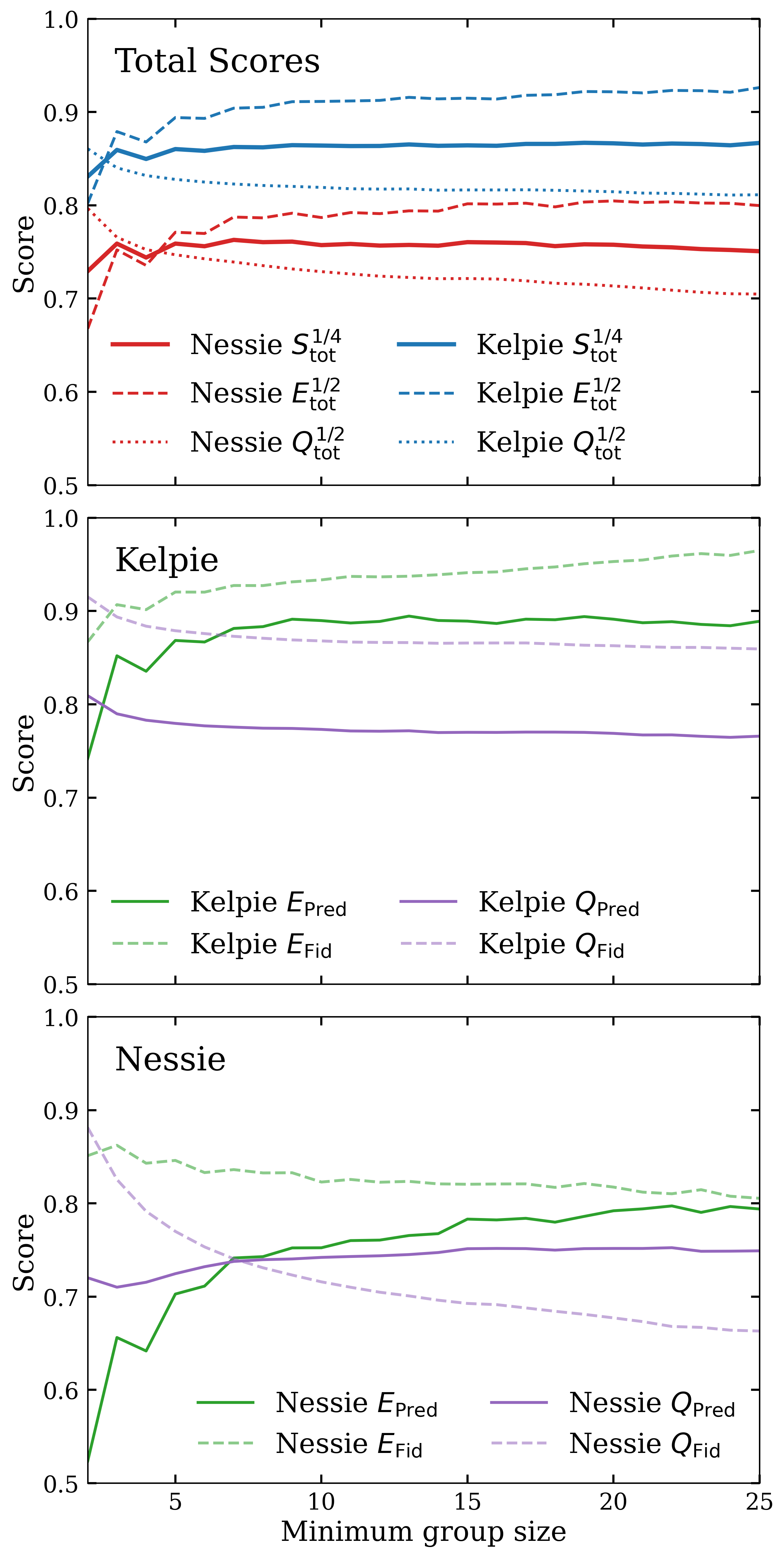}
    \caption{Comparison of Nessie and Kelpie groupfinder performance, according to the bijective matching scheme. Top: The combined $S_{\rm tot}^{1/4}$ objective score, $E_{\rm tot}^{1/2}$ efficiency/completeness score, $Q_{\rm tot}^{1/2}$ purity score for Kelpie and Nessie. Middle: The bidirectional matching scores for efficiency $E_{\rm Pred}$, $E_{\rm Fid}$ and purity $Q_{\rm Pred}$, $Q_{\rm Fid}$ evaluated against the Kelpie groups. Bottom: Same as the middle, but for the Nessie rather than the Kelpie groups. See equations \ref{eq:eff}, \ref{eq:purity} for the mathematical definitions of $E$ and $Q$.}
    \label{plot:s_tot_n_members}
\end{figure}

Figure \ref{plot:s_tot_n_members} shows the results of the bijective matching metrics, with a minimum varying group size. For each minimum group multiplicity the $S_{\rm tot}$ score is recalculated, meaning that each point on the x-axis still contains information from the larger groups as $S_{\rm tot}$ is a cumulative score. The top panel of Figure \ref{plot:s_tot_n_members} shows that the $S_{\rm tot}^{1/4}$ metric stays relatively constant from minimum group sizes of 5 and upwards. The general characteristics of the combined $E_{\rm tot}^{1/2}$ and $Q_{\rm tot}^{1/2}$ are similar too, with efficiency being higher than purity by $\sim 10$\% for both groupfinders.
The two panels below let us understand what drives the discrepancy in scoring. The quantity $E_{\rm Fid}$ describes completeness, while $E_{\rm Pred}$ describes spuriousness. Both finders show higher levels of spuriousness than completeness, however for Nessie this is particularly acute in the lower multiplicity regime between 2 - 10 group members. At higher multiplicities, the $E_{\rm Fid}$-$E_{\rm Pred}$ gap closes and the two metrics approach equality. $Q_{\rm Fid}$ and $Q_{\rm Pred}$, similar in their meaning but addressing the quality within groups, show a contrasting story between Nessie and Kelpie. Kelpie consistently has a higher $Q_{\rm Fid}$ than $Q_{\rm Pred}$, meaning that although 'true' galaxy members are assigned at a higher rate of $>85\%$, the rate of spurious members is also high. For Nessie, this trend is reversed, with $Q_{\rm Fid}$ lower than $Q_{\rm Pred}$, except in the multiplicity range between 2 - 7. We note that the $Q_{\rm Pred}$ for Kelpie remains higher than Nessie throughout the range.

In comparison to other examples of $S_{\rm tot}$ optimisations in the literature, \citetalias{robotham2011MNRASGalaxyMassAssembly}  quotes an optimisation score of $S_{\rm tot}=0.41$ ($S_{\rm tot}^{1/4}=0.80)$, tuning the G3Cv1 method against the GALFORM simulation, while \citet{bravoDeepExtragalacticVIsible2025}, tuning the same method against a Shark mock, quote an $S_{\rm tot}=0.17$ ($S_{\rm tot}^{1/4}=0.64$). We attribute the large gap in optimisation score to two factors, first the sub-optimal choice of \texttt{HBT-HERONS} group definitions in \citet{bravoDeepExtragalacticVIsible2025}, and second the simplified method of satellite placement in the GALFORM mocks used in the original \citetalias{robotham2011MNRASGalaxyMassAssembly} work. Despite this lower score, the linking lengths returned by the optimisation is approximately the same between Shark and GALFORM for G3Cv1. Nessie, in \citet{lambert2025NessieRustPoweredFast}, achieves an optimisation score of $S_{\rm tot}$ = 0.38 ($S_{\rm tot}^{1/4}=0.79)$ on the same GALFORM mock, validating the claim that the difference in clustering between Shark and GALFORM is driving this change given the Nessie $S_{\rm tot}$ score measured in this study.

Overall, we see that both groupfinders are well fit to the underlying dataset, achieving good optimisation scores. However, Kelpie shows noticeably improved efficiency and purity in the groups found on both the Shark and TNG300 mocks.
\subsection{Spurious groups}
\begin{figure}
    \centering
    \includegraphics[width=\columnwidth]{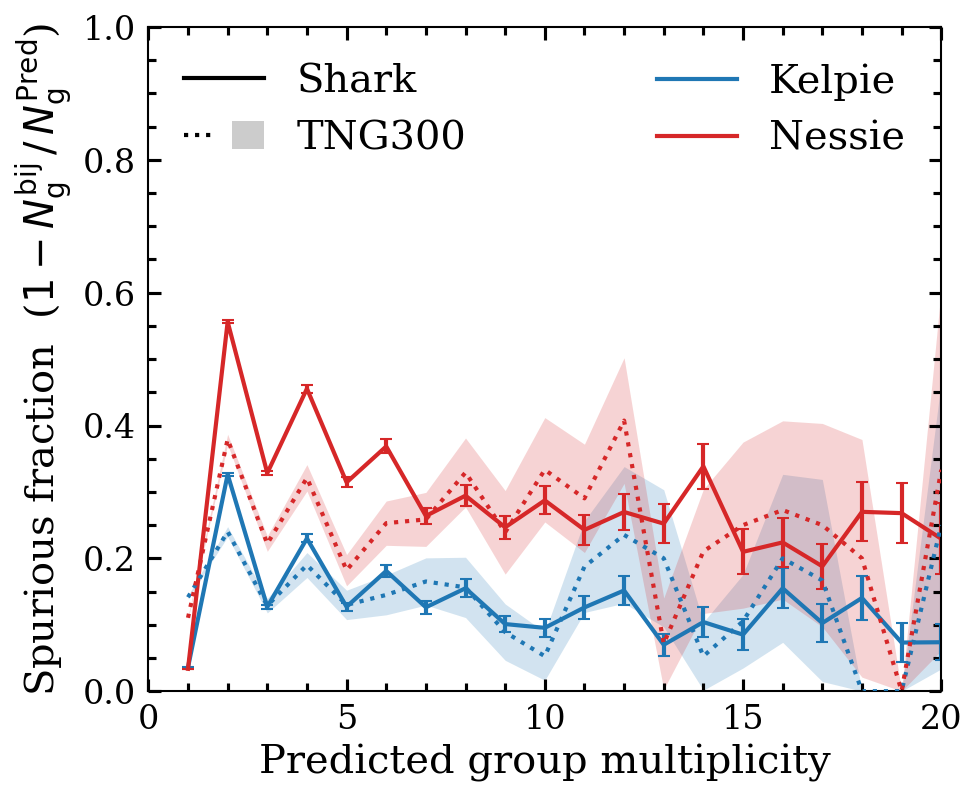}
    \caption{A depiction of the rate of spurious group detections as a function of found group multiplicity. We define this fraction in terms of bijectively matched groups that share $> 50\%$ of their members. Errors are from the binomial count of groups, shown as error bars in the case of the Shark mock, and shaded regions in the case of the TNG300 mock.}
    \label{plot:spurious_multi}
\end{figure}

In the previous subsection we observed that spurious groups, particularly with multiplicities between 2-10, are problematic for the Nessie groupfinder. We explore this issue more thoroughly. First, we look at the rate of spurious groups of Nessie and Kelpie in the Shark and TNG300 mocks in Figure \ref{plot:spurious_multi} as a function of multiplicity. We define a spurious group as a group that has $\leq50\%$ of galaxies in common with a group in the fiducial groupset. We show that Nessie has a consistently higher rate of spurious groups found than Kelpie. In the Shark mock, both groupfinders show the spurious group fraction is highest for multiplicities between 2 - 7, although the TNG300 mock does not replicate this. We hypothesise this is due to the placement of the TNG300 mock at redshift 0.2. This means the regions of higher galaxy density at lower redshift arising from the flux limit of the survey are not represented. We expect these denser regions to be harder for both groupfinders to avoid spurious group detections. 

\begin{figure}
    \centering
    \includegraphics[width=\columnwidth]{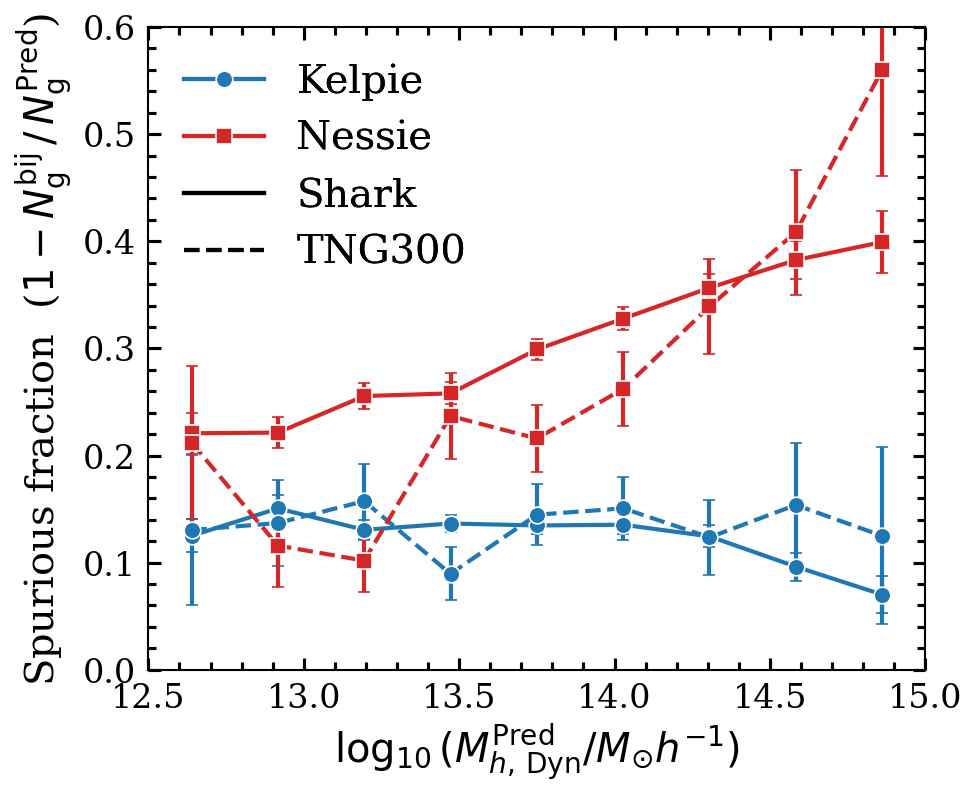}
    \caption{The fraction of spurious detection of galaxy groups identified by both Nessie and Kelpie groupfinders, on our Shark and TNG300 mock catalogues. Spurious detection is defined as a predicted group without a bijectively matched counterpart in the fiducial simulated group catalogue.  Mass here is the dynamical mass calculated from equation \ref{eq:dynmass_log}, and the minimum group multiplicity for those groups plotted is 5. Error bars show the binomial standard error.}
    \label{plot:spurious_dyn}
\end{figure}

Figure \ref{plot:spurious_dyn} shows the spurious group detection now as a function of dynamical mass. Here, Nessie performs the worst on the shark mock, but comparable to Kelpie on the TNG300 mock at lower halo masses. However, the rate of spurious group detection increases dramatically as the dynamical estimate of halo mass also increases, rising from $\sim20\%$ at $10^{12.5}M_\odot h^{-1}$ to $\sim50\%$ at $10^{15}M_\odot h^{-1}$. Intuitively, we can understand this as false detections are more likely to occur for groups of galaxies that are farther apart; if they are closer together they are probably in a true bound structure. This is of particular consequence when deriving a HMF, where the dynamical mass dependency of this bias will skew the measurement on the high mass end unless treated with sufficient care.

\subsection{Sensitivity to stellar masses and the SHMR}
\begin{figure}
    \centering
    \includegraphics[width=\columnwidth]{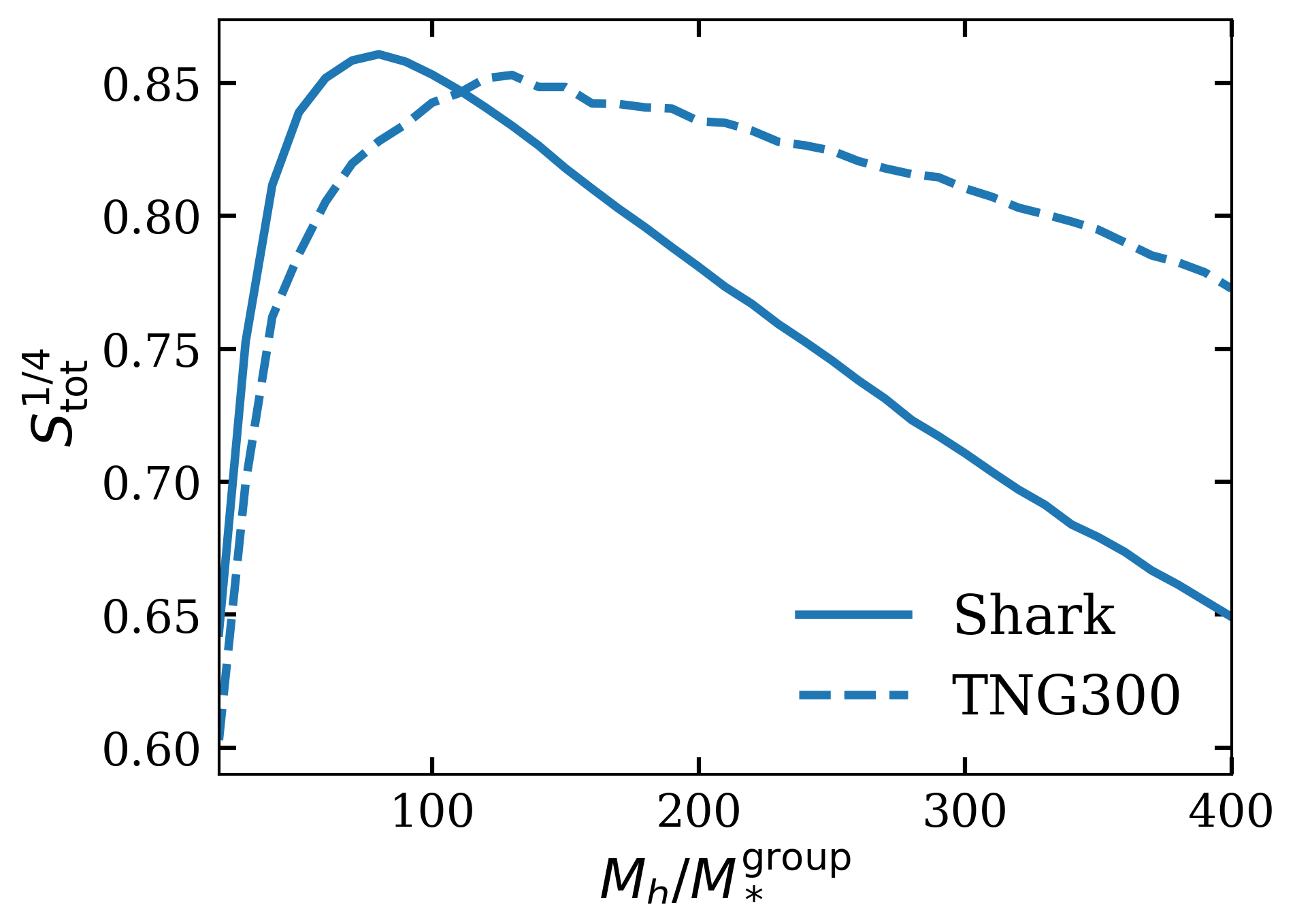}
    \caption{Kelpie performance, according to the bijective matching score $S_{\rm tot}^{1/4}$, when substituting the empirical SHMR relation of \citet{li2025AWeaklensingconstraints} with varying stellar mass to halo mass ratios $M_h/M_*^{\rm group}$. Performance is evaluated against the fiducial groupsets of the Shark and TNG300 mocks. Kelpie's free parameters, $\alpha$ and $\beta$, are kept fixed to 6.3 and 2.0 respectively.}
    \label{plot:shmr_fixed}
\end{figure}

In this subsection we evaluate the sensitivity of Kelpie to assumption of the SHMR and accurate galaxy stellar masses. We do this by varying both, and quantifying the changes in the $S_{\rm tot}^{1/4}$ metric. First we look at the SHMR. Instead of using the empirically measured relation of \citet{li2025AWeaklensingconstraints}, we set a varying stellar mass to halo mass relation $M_h/M_*^{\rm group}$. This is shown in Figure \ref{plot:shmr_fixed}, for both the Shark and TNG300 mocks. For reference the relation of \citet{li2025AWeaklensingconstraints} lies approximately on the $M_h/M_*^{\rm group} = 100$ line.
Here we see that $S_{\rm tot}^{1/4}$ scores remain high for a wide range of $M_h/M_*^{\rm group}$ values, but showing a similar asymmetry as Figure \ref{plot:s_tot_map_keplie}, where too high membership thresholds lead to a more rapid fall off in $S_{\rm tot}^{1/4}$. The TNG300 mock shows similar trends, although the peak in $S_{\rm tot}$ occurs later, and the descent in score afterwards is more gradual. The point to point variation is also greater but we attribute this to the smaller sample size of TNG300 mock vs Shark. For an SHMR that lies between $\sim 50$ and $\sim 200$ we yield a higher $S_{\rm tot}^{1/4}$ score than Nessie. 

\begin{figure}
    \centering
    \includegraphics[width=\columnwidth]{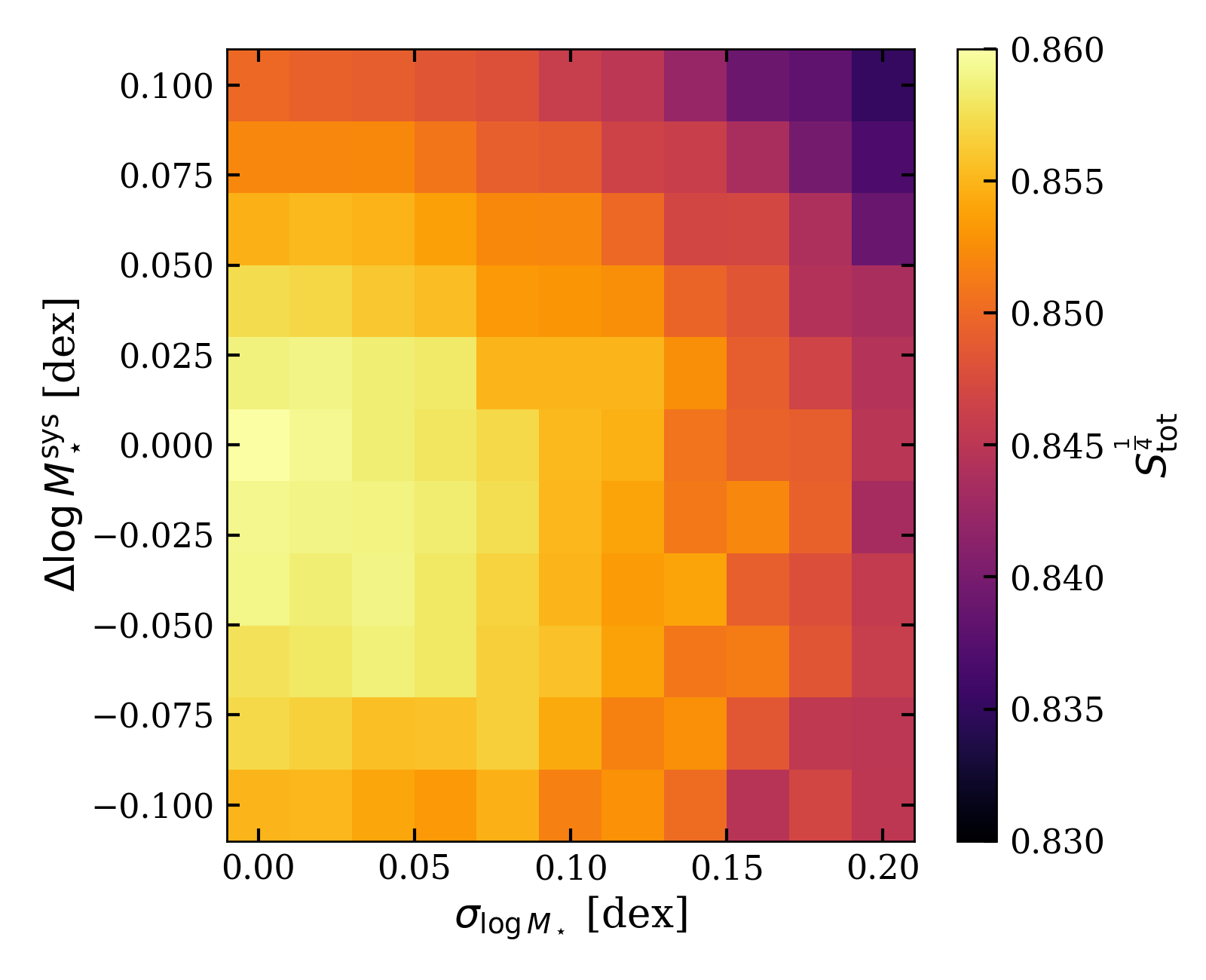}
    \caption{The bijective scoring metric $S_{\rm tot}^{1/4}$ of the Kelpie groupfinder for the Shark mock catalogue, where the galaxy stellar masses have been offset by a systematic $\Delta\log M_*^{\rm sys}$ and random $\sigma_{\log M_{*}}$ component. $\Delta\log M_*^{\rm sys}$ and $\sigma_{\log M_{*}}$ are given in dex.}
    \label{plot:stot_map_sys_rand_offset}
\end{figure}

In terms of quantifying the dependence on accurate stellar masses, Figure \ref{plot:stot_map_sys_rand_offset}, shows the $S_{\rm tot}^{1/4}$ values for Kelpie groups where we have varied the galaxy stellar masses in the Shark mock by both a systematic and random offset up to $\pm$0.1 and +0.2 dex respectively. We expect realistic worst case scenarios to lie within this range for the stellar masses derived for the GAMA survey, where the methods of the two Data Management Units (DMUs) containing stellar mass estimations \citep{taylor2011MNRASGalaxyMassAssembly, robotham2020MNRASProSpectgeneratingspectral} both quote errors of $\sigma_{\log M_*}\sim0.1$ dex. The systematic offset between these two methods is quoted as 0.06 dex \citep{driver2022MNRASGalaxyMassAssembly}. We find little deviation in $S_{\rm tot}$ with these errors, although the highest $S_{\rm tot}^{1/4}$ values of 0.86 occur where there is no scatter, and the lowest lie on the extremes of very high systematic offsets and very high random scatter. However, the final $S_{\rm tot}^{1/4}$ scores for the worst case shown are still above 0.83, and so shows only a 3\% decrease in performance.

These two metrics show that the Kelpie groupfinder is moderately insensitive to the choice of SHMR and to its dependence on stellar mass fitting accuracy. In addition, the relative insensitivity in tuning seen in Figure \ref{plot:s_tot_map_keplie} shows Kelpie is generally insensitive in terms of performance given any reasonable choice of parameters and assumptions of SHMR and stellar mass estimation accuracy.

\subsection{Matched groups and halo masses}
\label{sec:matching_sharks_groups}
\begin{figure}
    \centering
    \includegraphics[width=\columnwidth]{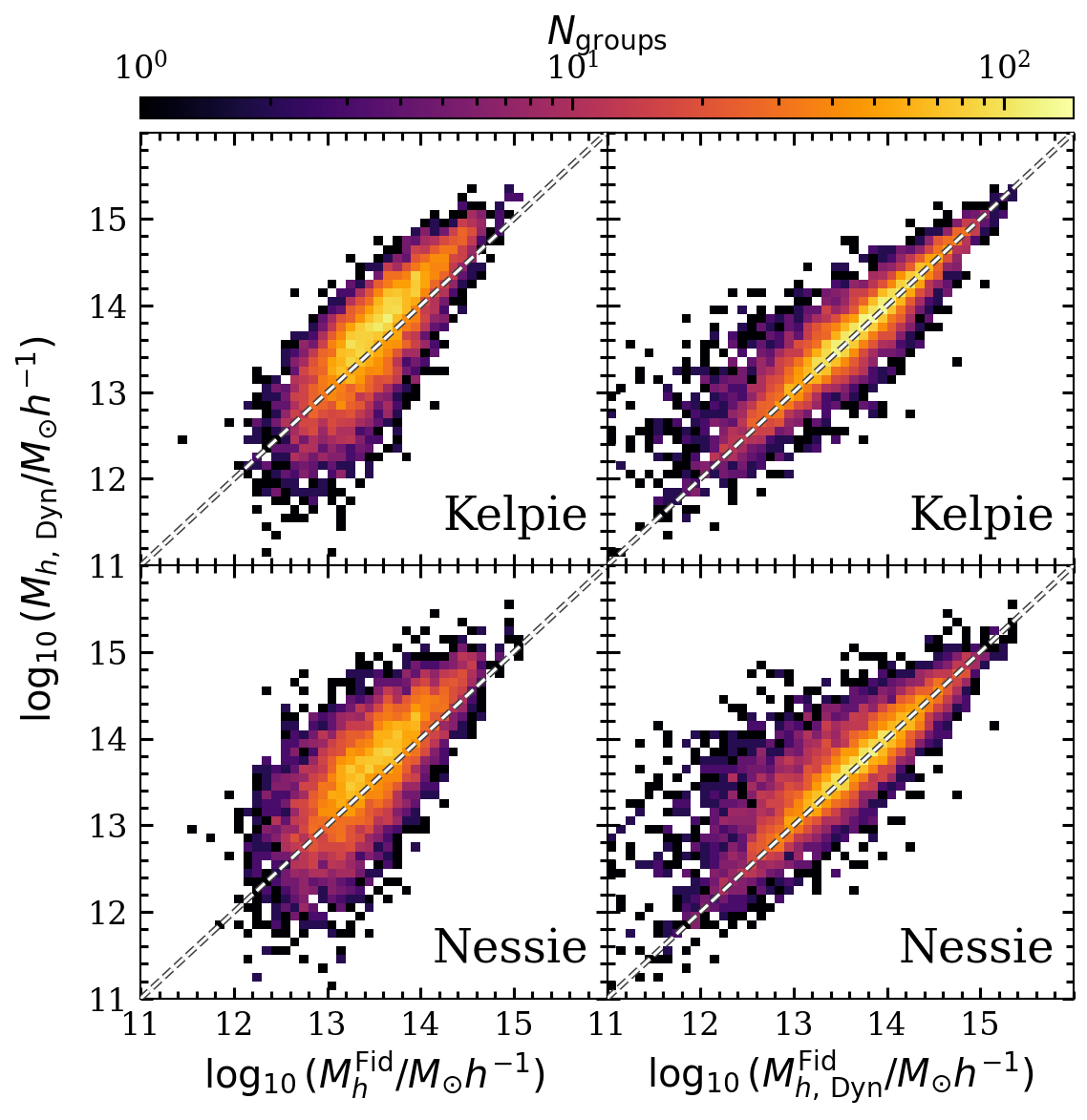}
    \caption{A comparison of dynamical group masses, against those of a fiducial group set defined by the Shark simulation. Groups presented share $>50\%$ of their members with the fiducial group set, and have 5 or more members. A dashed 1:1 line is shown on all subplots. Upper left: Dynamical halo masses of Kelpie groups against the fiducial masses of mock Shark groups. Lower left: Same as upper left but for Nessie groups. Upper right: Dynamical group masses for Kelpie groups against fiducial group masses derived using the dynamical mass estimator. Lower right: Same as upper right but for Nessie groups.}
    \label{plot:masses_Shark}
\end{figure}

In this section we compare the dynamical masses of Kelpie and Nessie groups. Figure \ref{plot:masses_Shark} depicts the dynamical masses of the Kelpie and Nessie groups against the fiducial masses of the groups found from Shark mock groups, and the dynamical masses of the fiducial mock groups, found through the application of Equation \ref{eq:dynmass_log} to the fiducial group member galaxies. On the left side, the dynamical mass estimates of both Kelpie and Nessie show a consistent offset from the 1:1 line. This however is not of major concern, given our earlier choice to fix the A parameter in Equation \ref{eq:dynmass_log} to 10 instead of fitting to the mock catalogues we use, such as in \citet{driverEmpiricalMeasurementHalo2022, vankempen2025GroupTherapyHalos}. The bias of the dynamical mass estimator is a well documented feature (see \citealt{robotham2011MNRASGalaxyMassAssembly, driverEmpiricalMeasurementHalo2022, vankempen2025GroupTherapyHalos, mariniDetectingClustersGroups2024} for a detailed analysis). For our purposes, we notice a distinctly tighter scatter in dynamical mass of the Kelpie groups, relative to the Nessie groups. This is likely caused by fewer interlopers in galaxy groups, which agrees with the comparisons of the $Q_{\rm tot}^{1/2}$ metric in Section \ref{sec:mock_application}. To quantify this spread, we measure a median offset of Kelpie dynamical masses from the fiducial halo masses of $\Delta_{\rm median}= +0.18$ dex, with a $\sigma_{\rm NMAD} =0.32$ dex. For Nessie, these numbers are $\Delta_{\rm median}= +0.21$ dex and  $\sigma_{\rm NMAD} =0.36$ dex.

Using the matched groups, we also compare predicted and fiducial groups using a common (dynamical) mass estimator in the same Figure \ref{plot:masses_Shark}, sidestepping the inconsistencies between the fiducial particle based halo mass definition and our choice of dynamical mass estimator. In the both panels on the right side in Figure \ref{plot:masses_Shark} we see common features; that mass is well recovered between the predicted and fiducial groups with much less skew than in the left side panels. There is a consistent scatter above the 1:1 line for both Kelpie and Nessie, however the scatter is increased in the case of Nessie, where fewer groups lie on the 1:1 line and more groups are scattered above it. Again, the likely cause for this is the increased number of interlopers in Nessie groups, reflected in the lower purity statistics. To quantify these differences, Kelpie shows a $\Delta_{\rm median}= +0.04$ dex and  $\sigma_{\rm NMAD} =0.17$ dex from the fiducial group dynamical masses, whereas for Nessie these numbers are $\Delta_{\rm median}= +0.06$ dex and  $\sigma_{\rm NMAD} =0.22$ dex.

\subsection{SHMR mass estimation}
\begin{figure}
    \centering
    \includegraphics[width=\columnwidth]{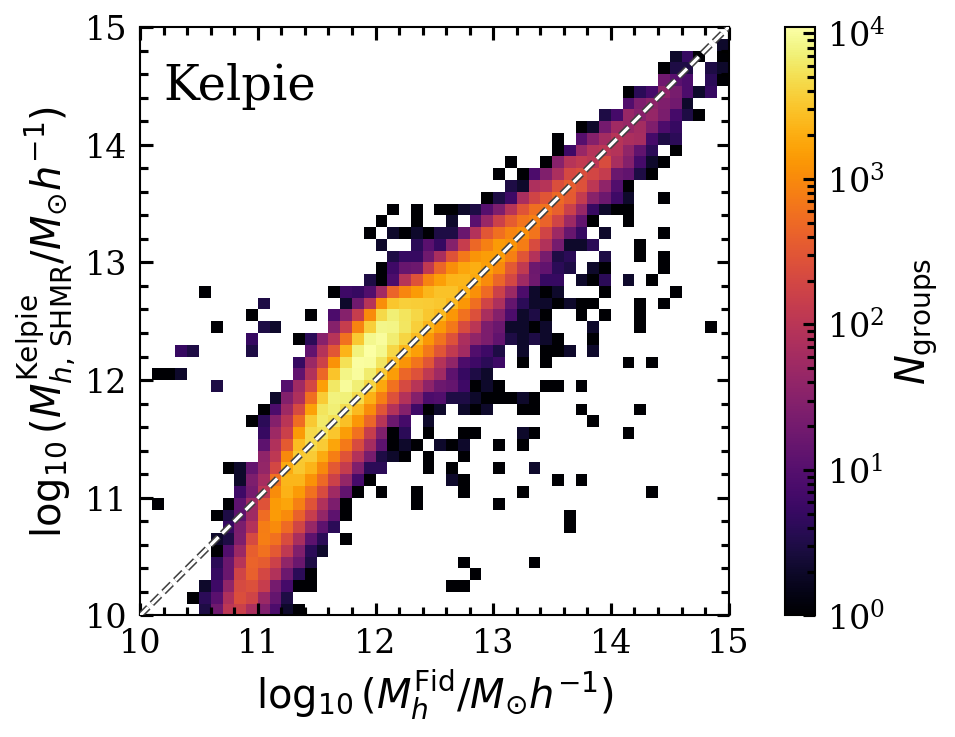}
    \caption{A comparison of halo masses for groups that have been bijectively matched with the fiducial Shark mock catalogue. The x axis shows the fiducial mass of the Shark group, the y axis the mass implied by the SHMR of \citet{li2025AWeaklensingconstraints} employed on the groups found by Kelpie. There is no lower limit on group multiplicity set for this plot, unlike those depicting dynamical masses. A dashed 1:1 line is also shown.}
    \label{plot:shark_shmr}
\end{figure}

\begin{figure}
    \centering
    \includegraphics[width=\columnwidth]{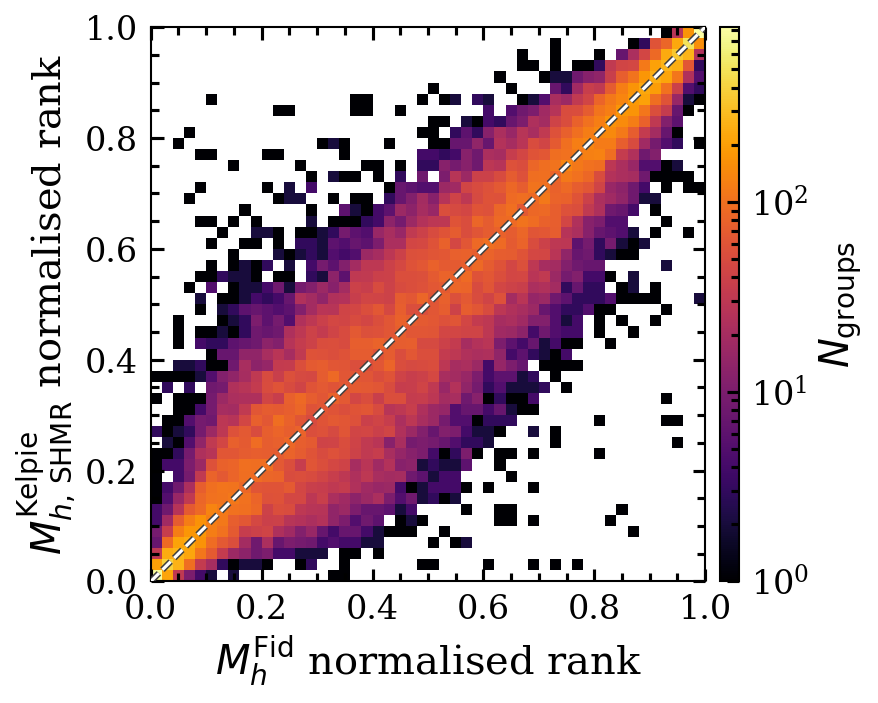}
    \caption{A comparison between the normalised rank of each galaxy group between bijectively matched groups of two or more members between Kelpie SHMR estimated and Shark fiducial group masses. 0 is the least massive group in each sample and 1 the most massive. A dashed 1:1 line is also shown. }
    \label{plot:shark_shmr_rank}
\end{figure}

Evaluating now the performance of the SHMR against the Shark mock, we show the SHMR implied halo mass of Kelpie groups against the fiducial masses of the Shark simulation in Figure \ref{plot:shark_shmr}, for groups with any multiplicity. The SHMR halo masses follow a much tighter distribution than that of the dynamical masses. This is expected given the consistency between the \citet{li2025AWeaklensingconstraints} SHMR and that of the Shark mock catalogue. However Kelpie does produce a slight overestimation of the fiducial halo mass at the low mass end, as the linear relation we adopt does not reproduce the low-mass knee at $M_h \sim 10^{12}$ $M_{\odot}h^{-1}$ that is present in both the TNG300 and Shark mocks. Figure \ref{plot:shark_shmr_rank} shows the normalised rank of each galaxy group between bijectively matched groups of two or more members between Kelpie and Shark, where 0 is the least massive group in each sample and 1 the most massive. For reference a halo with mass $10^{13}$ lies at a rank of $\sim0.6$ for both the Kelpie and fiducial groups. The rankings between the two are relatively consistent, albeit with increasing spread as the ranks go lower, which is largely driven by the increase in the number of groups at lower halo masses. This consistent ordering of groups means that replacing the group mass estimates in the final catalogue with a different SHMR-implied mass would likely be sufficient to recover the new mass rankings.

\subsection{Lower multiplicity groups}
We now evaluate Kelpie at low multiplicity, the regime in which both finders have the lower group finding efficiency. Table~\ref{tab:lowmult} gives the purity and completeness of both finders for $2 \leq N \leq 5$.

The clearest difference is how many groups each finder predicts. Before any matching, Nessie predicts 1.6--1.8 times as many groups as there are fiducial groups at each $N \leq 5$ in Shark (1.1--1.3 in TNG300). Kelpie predicts 1.13--1.22 times as many (0.93--0.97 in TNG300). Nessie's excess consists of chance projections: in Shark, 52.8\% of Nessie's predicted pairs are spurious, compared with 30.8\% for Kelpie. The gap widens with richness, and by $N=4$ Nessie's spurious fraction is about four times Kelpie's. Among predicted groups that do correspond to a fiducial group, the two finders perform similarly in Shark: at $N=3$, 30.6\% and 30.8\% are a fiducial group plus interlopers. Kelpie's advantage at low multiplicity therefore comes mainly from rejecting spurious systems.

Completeness is comparable, but the two finders fail in different ways. Both recover 64--75\% of fiducial pairs and 50--58\% of fiducial triples exactly. Kelpie loses more fiducial pairs outright (9.0/28.2\% for Shark/TNG300, against 3.3/15.6\%), whereas Nessie more often absorbs them into a larger predicted group (26.9/17.6\%, against 16.3/8.2\%). From $N = 4$ to $N = 5$, neither finder loses more than 2\% of fiducial groups. The low-multiplicity limitation is therefore one of purity rather than completeness.

As a result, Kelpie reaches a given reliability one to two members smaller than Nessie (Figure~\ref{plot:spurious_multi}). Kelpie's predicted triples are 89.4/97.5\% free of chance projections, comparable to Nessie's predicted groups of four to five members (85.7--92.6/97.1--97.4\%).

\begin{table}
\centering
\caption{Low-multiplicity performance. Panels (a), (b) and (e) describe the predicted groups. Panels (c) and (d) describe the fiducial groups. A predicted group is \emph{exact} if its membership matches a fiducial group exactly, and \emph{spurious} if no single fiducial group contributes more than one of its members. A fiducial group is \emph{lost} if no predicted group recovers it. The fiducial sample contains 36\,977/9\,823/4\,083/2\,358 (Shark) and 3\,374/1\,017/471/239 (TNG300) groups at $N=2$--5. Binomial uncertainties are $\lesssim 1\%$ for Shark and $\lesssim 3\%$ for TNG300.}
\label{tab:lowmult}
\begin{tabular}{lcccc}
\toprule
 & \multicolumn{2}{c}{Kelpie} & \multicolumn{2}{c}{Nessie} \\
\cmidrule(lr){2-3}\cmidrule(lr){4-5}
$N$ & Shark & TNG300 & Shark & TNG300 \\
\midrule
\multicolumn{5}{l}{\textit{(a) Spurious fraction of predicted groups (\%)}} \\
2 & 30.8 & 14.9 & 52.8 & 27.9 \\
3 & 10.6 & 2.5 & 27.1 & 8.9 \\
4 & 3.5 & 0.9 & 14.3 & 2.9 \\
5 & 1.3 & 0.0 & 7.4 & 2.6 \\
\midrule
\multicolumn{5}{l}{\textit{(b) Exact fraction of predicted groups (\%)}} \\
2 & 64.5 & 66.5 & 43.0 & 56.2 \\
3 & 48.9 & 53.5 & 31.2 & 40.6 \\
4 & 36.7 & 38.2 & 23.0 & 29.6 \\
5 & 30.6 & 32.5 & 19.1 & 24.5 \\
\midrule
\multicolumn{5}{l}{\textit{(c) Fiducial groups recovered exactly (\%)}} \\
2 & 74.6 & 63.7 & 69.9 & 66.8 \\
3 & 58.1 & 50.2 & 55.6 & 51.8 \\
4 & 44.6 & 35.5 & 40.7 & 34.4 \\
5 & 34.7 & 31.4 & 30.3 & 27.6 \\
\midrule
\multicolumn{5}{l}{\textit{(d) Fiducial groups lost (\%)}} \\
2 & 9.0  & 28.2 & 3.3  & 15.6 \\
3 & 1.6  & 6.9  & 1.4  & 3.2  \\
\midrule
\multicolumn{5}{l}{\textit{(e) Predicted-to-fiducial group count, $N_{\rm pred}/N_{\rm fid}$}} \\
2 & 1.16 & 0.96 & 1.63 & 1.19 \\
3 & 1.19 & 0.94 & 1.78 & 1.28 \\
4 & 1.22 & 0.93 & 1.77 & 1.16 \\
5 & 1.13 & 0.97 & 1.59 & 1.13 \\
\bottomrule
\end{tabular}
\end{table}

In summary, in this Section we have evaluated the performance of both groupfinder on the Shark and TNG300 mocks, and found that Kelpie is consistently better performing in completeness/efficiency and purity metrics, and this gain is moderately insensitive to the model assumptions and mock dataset.

\section{Application to GAMA}
\label{sec:gama_application}
Having tuned and evaluated the performance of Kelpie on mock galaxy catalogues, we now apply our algorithms to GAMA, adopting the free parameter values in the caption of Table \ref{tab:groupfinders}. We generate similar plots to Section \ref{sec:mock_application}, to check consistency in performance between the two groupfinders in simulated and observational datasets. In Appendix \ref{ap:comp_g3c} we compare the Kelpie and Nessie groups directly with the latest \citetalias{robotham2011MNRASGalaxyMassAssembly} catalogue, \texttt{G3Cv10}.

\begin{figure}
    \centering
    \includegraphics[width=\columnwidth]{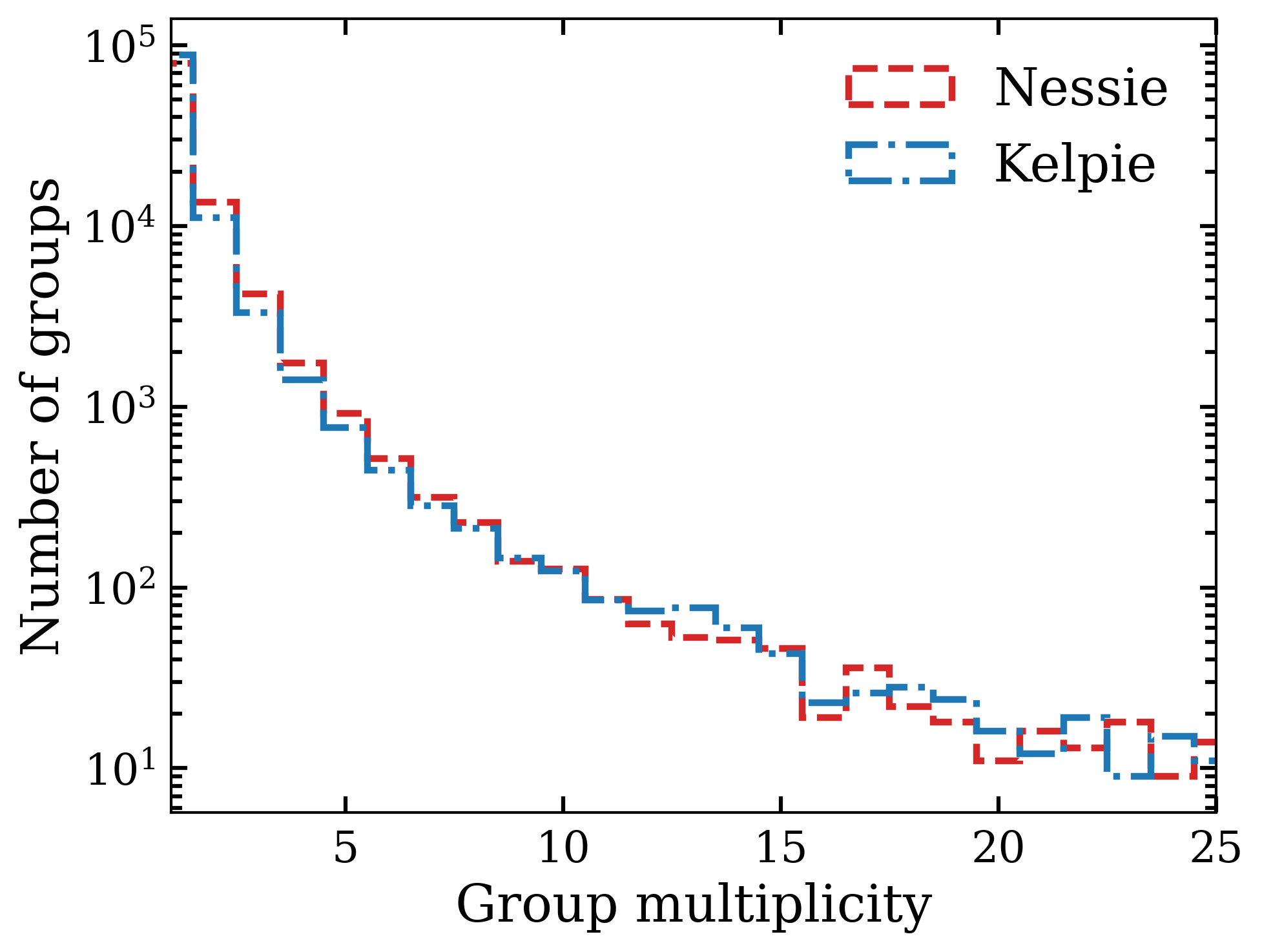}
    \caption{Group multiplicity in the GAMA regions, in groups found by Kelpie and Nessie. Similar features can be found in Figure \ref{plot:hist_shark}, where Nessie finds fewer singleton groups, but more groups from $2 <N_g < 10$. }
    \label{plot:hist_gama}
\end{figure}

Figure \ref{plot:hist_gama} shows the multiplicity histogram of groups found in the GAMA survey. When we compare to Figure \ref{plot:hist_shark}, the same multiplicity histogram but for Shark, we see the same trends: For both observations and mocks Kelpie has more singleton members than Nessie, but fewer groups with multiplicities between $2 < \rm{N_g} < 10$. This means Kelpie is finding fewer groups than Nessie in the multiplicity range that Nessie has the poorest efficiency and purity in the simulations. Given the consistency of the improvement, it seems reasonable to interpret this as a gain in accuracy in application to an observational dataset. 

\begin{figure*}
    \centering
    \includegraphics[width=\textwidth]{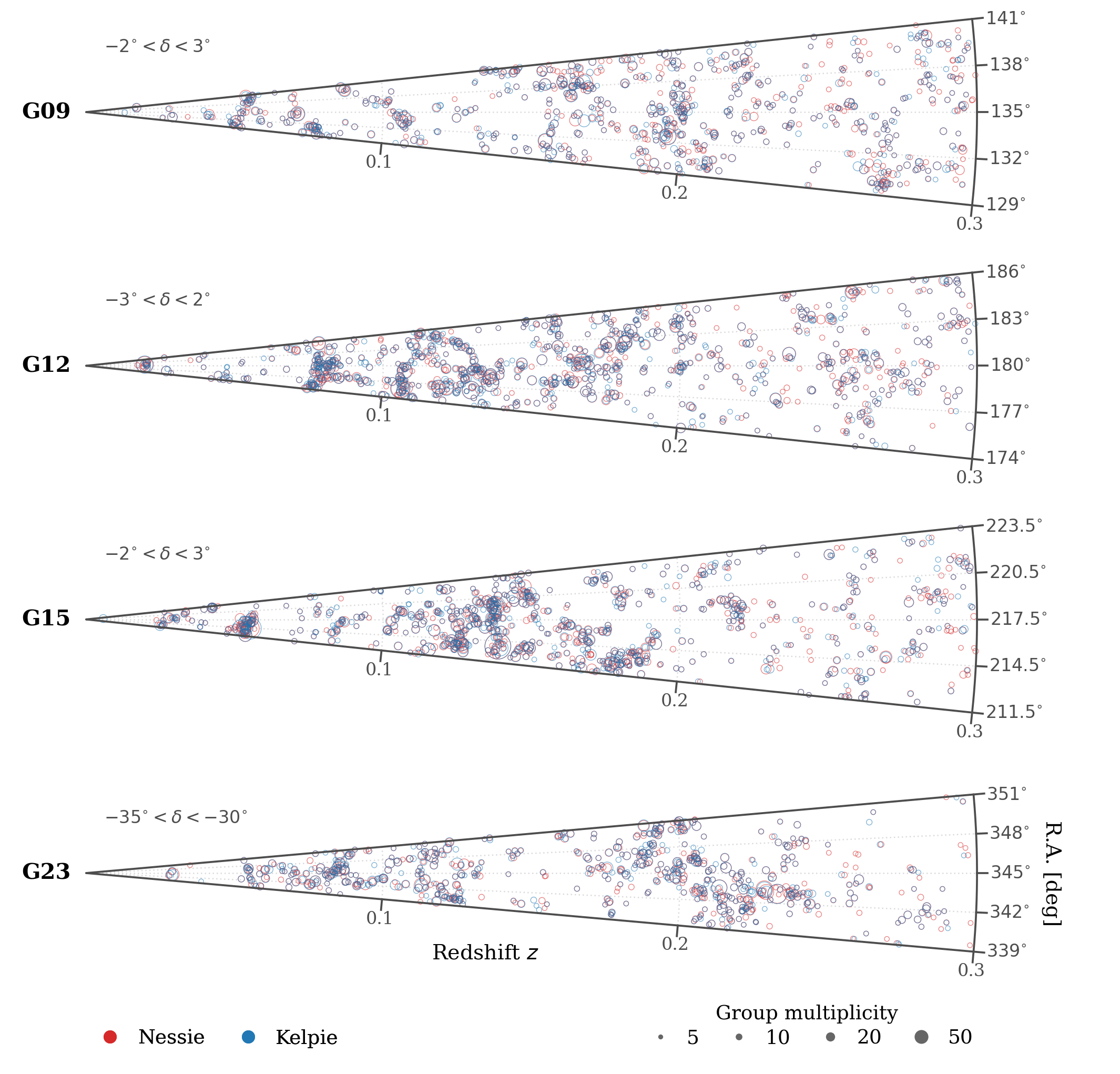}
    \caption{Groups found by both Kelpie and Nessie in the GAMA equatorial regions G09, G12, and G15, as well as the G23 region. The slices are across the full declination windows of each of the regions. Only groups with 5 or more members are shown.}
    \label{plot:wedge_plot_gama}
\end{figure*}

As a further check consistency, Figure \ref{plot:wedge_plot_gama} depicts the distribution of galaxy groups across redshift and RA. This plot shows the strong spatial overlap between the locations where Kelpie and Nessie groups are present. Filamentary structure, like in the GAMA G12 region at around redshift 0.2, is clearly visible in both group catalogues.

\subsection{GAMA halo masses}
\label{sec:gama_halo_masses}
\begin{figure}
    \centering    \includegraphics[width=0.8\columnwidth]{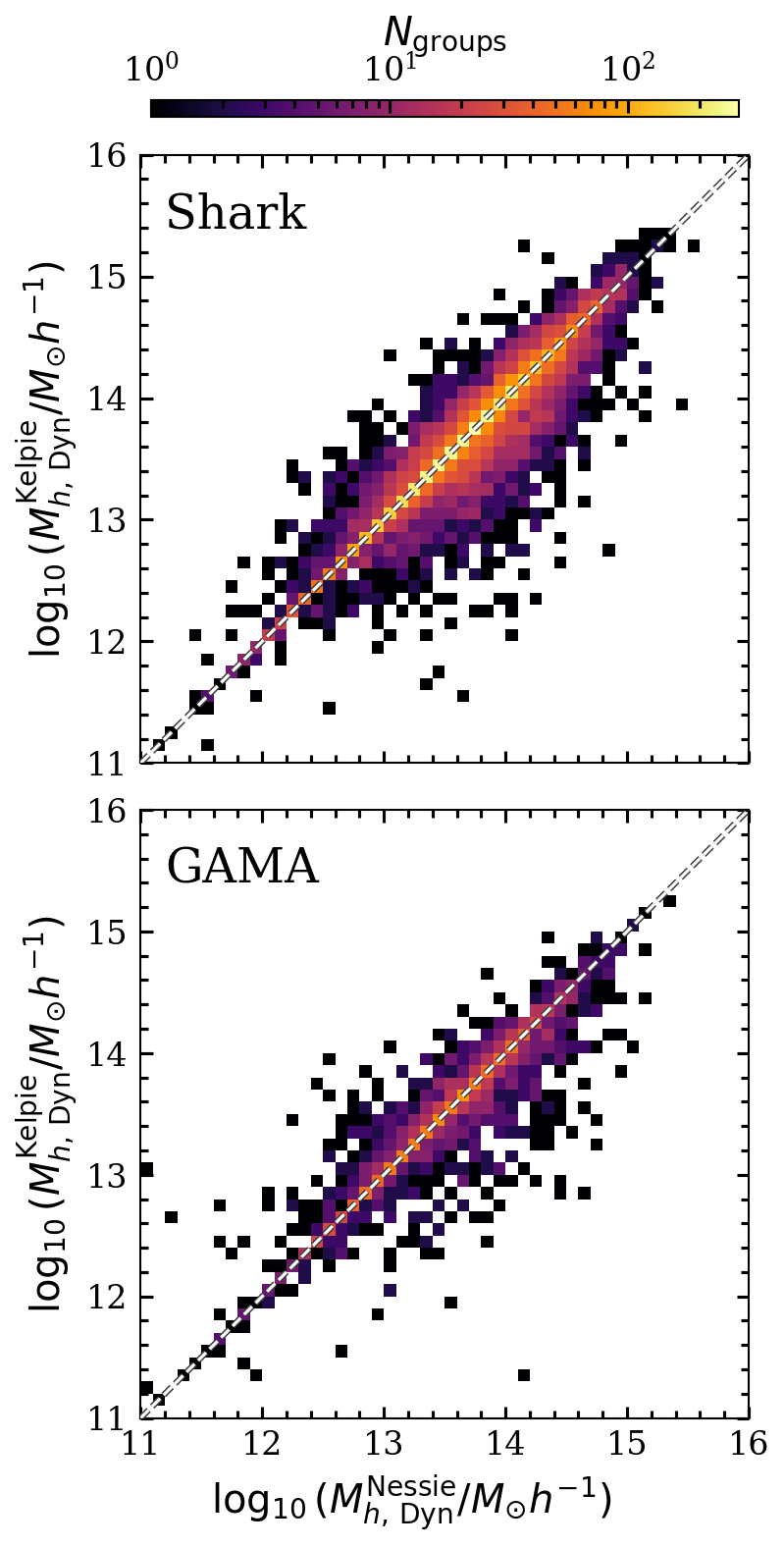}
    \caption{A comparison of dynamical mass estimate of bijectively matched galaxy groups found by Kelpie and Nessie, in the Shark mock and GAMA dataset. Only groups with $\geq5$ members are shown, as well as a dashed 1:1 line.}
    \label{plot:dyn_keplie_nessie_comp}
\end{figure}

We use the same methodology as Section \ref{sec:matching_sharks_groups}, matching groups bijectively, and generating heatmaps in Figure \ref{plot:dyn_keplie_nessie_comp} comparing the dynamical mass estimation of Kelpie and Nessie groups. This generates 2093 matching groups out of 2618 Kelpie groups and 2822 Nessie groups, for groups with a minimum of 5 members. For reference we also display the equivalent plot but for the Shark simulation. For both panels $\Delta_{\rm median}=0.00$, and $\sigma_{\rm NMAD}= 0.08/0.09$ for Shark/GAMA respectively, showing very good agreement between the properties of matched groups in both GAMA and Shark. 

\begin{figure}
    \centering
    \includegraphics[width=0.8\columnwidth]{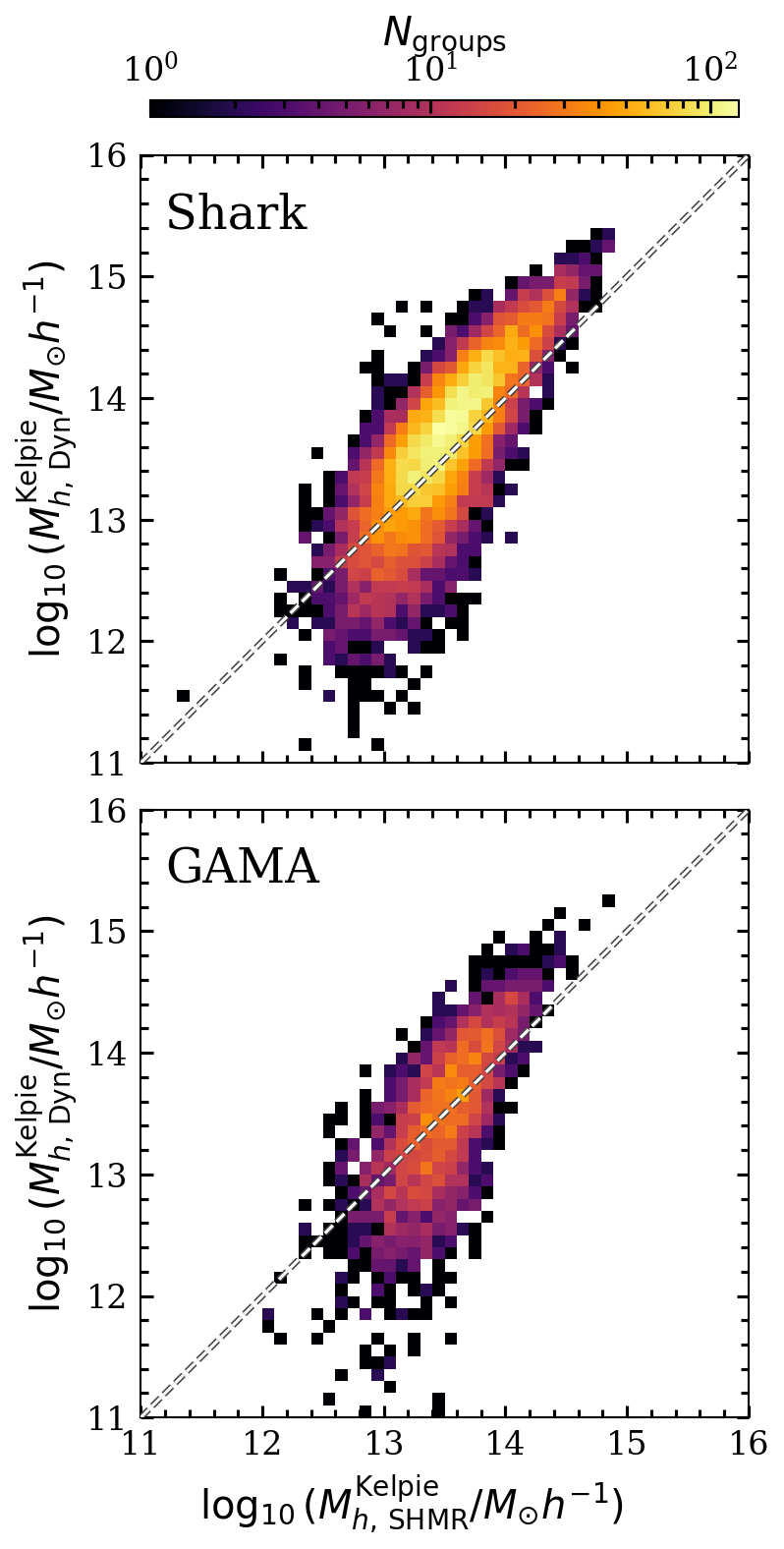}
    \caption{A comparison of the dynamical mass estimate versus the SHMR mass estimate for Kelpie groups, in the Shark mock and GAMA dataset. The SHMR assumes the relationship of \citet{li2025AWeaklensingconstraints}. Only groups with $\geq5$ members are shown, along with a dashed 1:1 line. }
    \label{plot:shmr_dyn_kelpie}
\end{figure}

We also verify the consistency of the performance of the SHMR mass estimator versus the dynamical mass estimator. This is shown in Figure \ref{plot:shmr_dyn_kelpie}, where we also compare the measured value on GAMA to those of the Shark mock. In Shark, the median offset is higher, with $\Delta_{\rm median}=0.18$ for Shark and $\Delta_{\rm median}=0.04$ in GAMA. This difference is being driven by the distribution within the relation. Specifically, it reflects the reduction in number of high mass groups, $>10^{14.5}M_{\odot}h^{-1}$, and increase in number of intermediate mass groups $~10^{13}M_{\odot}h^{-1}$ in the GAMA dataset relative to Shark. We discuss this further in Section \ref{sec:sharks-gama-comp}.

\subsection{Similarity scores}
\label{sec:stot_gama}
As an additional check on consistency we now repurpose the bijective matching scoring metric to give similarity scores between the groups found by Kelpie and Nessie. We used the same equations as in Section \ref{sec:tuning}, now setting the Kelpie groups to be the predicted set and Nessie groups to be the fiducial set. As the scoring is symmetrical, the fiducial/predicted ordering does not matter. Examining the Nessie and Kelpie groups for our datasets, and for $N_{min} > 3, 5, 10$ we present Table \ref{tab:gama_scores}.

\begin{table}
\centering
\caption{Results of using the bijective matching schema on Kelpie and Nessie groups against each other rather than a fiducial mock group set, quantifying the similarity of the two groupfinder catalogues. The minimum multiplicity for the bijective matching scheme is given by $N_{\rm min}$, and the number of groups meeting the multiplicity requirement is given by $N_g$ (Kel / Nes) for Kelpie and Nessie, respectively.}
\label{tab:gama_scores}
\begin{tabular}{|c|c|c|c|c|c|}
  \hline
  Dataset & $N_{\rm min}$ & $N_g$ (Kel / Nes) & $S_{tot}^{\frac{1}{4}}$ & $E_{tot}^{\frac{1}{2}}$ & $Q_{tot}^{\frac{1}{2}}$\\
  \hline
  Sharks & 3 & 26502 / 36251 & 0.87 & 0.86 & 0.88\\
  TNG300 & 3 & 2210 / 2749 & 0.90 & 0.90 & 0.90\\
  GAMA & 3 & 7348 / 8788 & 0.89 & 0.89 & 0.90\\
  \hline
  Sharks & 5 & 9855 / 11517 & 0.86 & 0.86 & 0.85\\
  TNG300 & 5 & 817 / 904 & 0.90 & 0.93 & 0.87\\
  GAMA & 5 & 2618 / 2822 & 0.87 & 0.88 & 0.87\\
  \hline
  Sharks & 10 & 3049 / 2803 & 0.86 & 0.88 & 0.85\\
  TNG300 & 10 & 230 / 221 & 0.85 & 0.87 & 0.83\\
  GAMA & 10 & 767 / 704 & 0.86 & 0.87 & 0.84\\
  \hline
\end{tabular}
\end{table}

Table \ref{tab:gama_scores} shows good agreement between the two groupfinders across all datasets and group multiplicity thresholds, with the $S_{\rm tot}$ score between 0.85 and 0.90 in all cases. Matching efficiency exceeds purity by $\sim5\%$. This consistency, combined with the analysis presented earlier in this Section, indicates that the performance of Kelpie on GAMA is comparable to its performance on the simulated lightcones, and that its groups and inferred halo masses are, in the metrics considered here, closer to those of the TNG300 and Shark simulations than those from Nessie. We now use both grouping algorithms to check the consistency between Shark and GAMA.

\subsection{Shark vs GAMA}
\label{sec:sharks-gama-comp}
\begin{figure*}
    \centering
    \includegraphics[width=\textwidth]{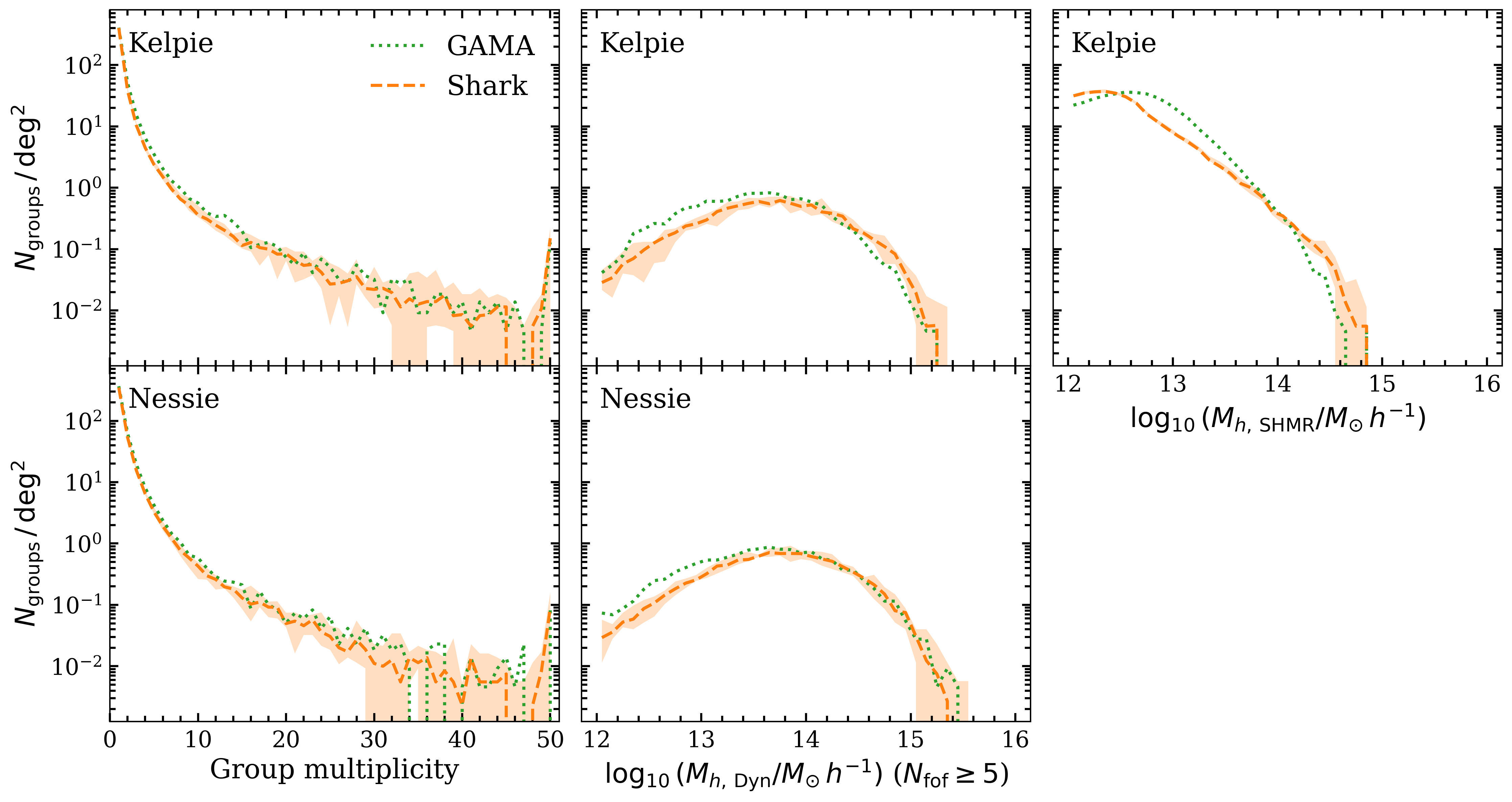}
    \caption{A comparison of the group number counts between the Shark and GAMA datasets. We use both the Kelpie (Upper plots) and Nessie (Lower plots) groupfinders. Errors (shaded regions) are calculated by subsampling the Shark mock volume to the area of GAMA, where we show the minimum and maximum values of the resample regions. The dashed line is the value for the whole sample. For the dynamical plots (middle), only groups with $\ge5$ members are shown. The top right plot, which depicts the mass estimation from Kelpie groups using the SHMR of \citet{li2025AWeaklensingconstraints}, has no minimum multiplicity set.}
    \label{plot:sharks-gama-comp}
\end{figure*}

Having generated and applied our group finding algorithms, we now check consistency between Shark and GAMA. We present Figure \ref{plot:sharks-gama-comp}, which compares the multiplicity, dynamical halo masses and SHMR halo masses. For the case of multiplicity, the trends between Shark and GAMA are the same when measured on either Kelpie or Nessie groups; GAMA has consistently more groups of intermediate and low multiplicities ($<10$ group members). The error bars show the minimum and maximum values obtained when the Shark mock is cut into six GAMA-sized regions of 160 sq deg, as we assume the sample variance to be the dominant source of the random error. In Appendix \ref{ap:group_radii_vd} we show the same figure but for the group radius $R_{50}$ and group velocity dispersion $\sigma_{\rm obs}$.

The comparison of the dynamical masses shows a consistent discrepancy between the Shark mock and the GAMA data: both Kelpie and Nessie groups show a shortfall in the number of groups in the Shark mock with dynamical halo masses of $\sim10^{13}M_{\odot}h^{-1}$. For the Kelpie groups there is a slight overabundance of groups with dynamical masses between $10^{14.5} M_{\odot}h^{-1}$ - $10^{15.1} M_{\odot}h^{-1}$. At higher masses the scatter between subsamples dominates. 

These trends continue for the number of groups per square degree counts when using Kelpie groups with the SHMR mass estimator. As we are able to drop the minimum group size requirement from 5 to 1, we can include significantly more groups with halo masses below $10^{13.5}M_{\odot}h^{-1}$. We see the difference in the counts of low-mass groups exaggerated below this limit, as well as a peak at $10^{13}M_{\odot}h^{-1}$ for GAMA and $10^{12.5}M_{\odot}h^{-1}$ for Shark. These regions still lie within the regions where the \citet{li2025AWeaklensingconstraints} relation is consistent with Shark, and only in mild ($<1\sigma$) tension with TNG300. Additionally, the overabundance of galaxy groups with estimated masses between $10^{14.5} M_{\odot}h^{-1}$ - $10^{15.1} M_{\odot}h^{-1}$ is more clearly resolved, and at greater tension w.r.t. the error implied by the scatter between our Shark sub volumes.  
 
\section{Conclusion}
\label{sec:conclusion}
We have described our new group finder, Kelpie. Kelpie is a halo-finder based method that we frame as a more flexible form of a FoF finder, where each link is dynamic at the per-galaxy level. By fixing the group-mass scaling through empirically motivated assumptions on the SHMR, the linking lengths are physically motivated yet predefined, placing Kelpie in the family of FoF finders and allowing it to be tuned in the same way. We also use explicit iteration until convergence is achieved, instead of the one-pass of classic FoF. We have run Kelpie on both simulations and the GAMA survey, resulting in a new group catalogue. We perform the same steps for the Nessie group finder, which has a near-identical framework to the group finder presented for the G3C group catalogue in \citetalias{robotham2011MNRASGalaxyMassAssembly}, and evaluate their performance against each other. We show a comparison with the \citetalias{robotham2011MNRASGalaxyMassAssembly} \texttt{G3Cv10} group catalogue directly in Appendix \ref{ap:comp_g3c}. Overall, we find:

\begin{itemize}
    \item Both groupfinders tune well to the Shark mock, with bijective matching scores in the same region to those of previous studies \citep{bravoDeepExtragalacticVIsible2025, lambert2025NessieRustPoweredFast, robotham2011MNRASGalaxyMassAssembly}. 
    \item Kelpie consistently outperforms Nessie on both the Shark and TNG simulation, with improvements in group finding efficiency of 0.12 ($+$16\%) and 0.08 ($+$12\%) for Shark and TNG300, respectively, and improvements in purity of 0.08 ($+$11\%) and 0.06 ($+$8\%), also respectively.
    \item The gain of Kelpie's performance over Nessie is greater for groups which have multiplicities $<10$ members, and higher ($>10^{14.5}M_{\odot}h^{-1}$) dynamical masses, although gains are shown across the board.
    \item Kelpie is moderately insensitive to both the assumption of a specific SHMR, tolerating changes in a fixed stellar mass to halo mass ratio of an order of magnitude without significant reductions in performance.
    \item Kelpie performance is stable to group multiplicities of $\geq3$ members, opening up a window in to the exploitation of GAMA group science below the multiplicity threshold of 5 set in previous work \citep{robotham2011MNRASGalaxyMassAssembly}.
\end{itemize}
Additionally, the low number of free parameters (2), as well as the flexibility and ease of re-tuning makes Kelpie suitable to use in forward modelling analysis, thus simplifying the accounting for the non trivial groupfinder errors as discussed in \citet{campbell2015MNRASAssessingColourdependentOccupation}.

The works of \citet{mariniDetectingClustersGroups2024, vankempen2025GroupTherapyHalos, vazquez-mataGalaxyMassAssembly2020, han2015MNRASGalaxyMassAssembly} point towards using group mass estimation from a LHMR/SHMR as superior way to probe lower mass halos and lower group multiplicities. Kelpie offers a methodologically consistent groupfinder to do this, underpinned by empirical measurements.

This gain we expect to be realised in application to GAMA data, however it is worth again making explicit note of the extra assumptions we make in this application of the halo-finder method. 
\begin{enumerate}
    \item The accuracy of the \citet{li2025AWeaklensingconstraints} SHMR for assigning group masses.
    \item The NFW profile, and concentration ratios in the construction of $P_M$
    \item Stellar masses have been accurately measured to $\sim0.2$ dex. 
    \item Shark and TNG300 make good approximations of the clustering dynamics seen in reality.
\end{enumerate}
 
Under these assumptions, we then compared our group catalogues for the Shark mock to GAMA, finding that both Kelpie and Nessie show a minor deficit of groups with halo masses $\sim10^{13}M_{\odot}h^{-1}$ in Shark, but only Kelpie suggests a slight overabundance of groups in Shark with halo masses $\gtrsim 10^{14.5}M_{\odot}h^{-1}$.

Implicitly, the use of the $S_{\rm tot}$ metric is another assumption made in this paper. This metric is well motivated and captures the objectives well in groupfinding, balancing global completeness, spuriosity, and group purity. However, it is one of many methods, and indeed different science goals can justify different optimisations. Comparing distributed/nebulous systems is a non-trivial and possibly non-solvable problem, and while the $S_{\rm tot}$ metric is powerful it is important to not conflate the pure metric maximisation with the scientific goal.

In the future, this groupfinder will be applied to the WAVES survey, as it was designed with this use case in mind. Lambert et al. (In prep) will investigate the effect of WAVES-like systematics in detail, modelling real survey masks, fibre assignment completeness \citep{tempel2020MNRASoptimizedtilingpattern}, and other sources of bias, all of which must be understood before the application to WAVES.

This groupfinder could also be improved by better modelling of the star forming/quiescent biases in the SHMR shown in \citet{tinkerProbingGalaxyhaloConnection2021}. The incorporation of photometric redshifts is also desirable, and the halo-finder framework has already been extended to this in \citet{yangExtendedHalobasedGroup2021}. Additionally the use of precomputed grids make the more expensive calculations in the setup of halo-finders feasible. Moving the halo-finder framework closer to a true probability, rather than the current pseudo probability, would lend its self to a more consistent framework.

Finally, more investigation is warranted into what is driving the discrepancy in scoring between Nessie and Kelpie. It is unclear whether the performance gain over Nessie would be replicated against all canonical FoF-based methods, or is specific to the comparison made here; Lambert et al. (in prep.) plan to test several groupfinders. This question is better explored through the lens of alterations to a canonical FoF algorithm, which is beyond the scope of this study. Increases in the dynamic ranges of galaxy linking, the conglomeration of galaxies into groups with one centre, rather than each being a node, and the joint LoS-plane of sky membership probability profiles (halo-finders more effectively penalise both distance on sky and redshift jointly) could be alterations made in future FoF algorithms that could improve performance. 

We publish the group catalogue alongside the Kelpie code in the following GitHub repository: \url{https://github.com/sampsussex/kelpie}.

\section*{Acknowledgements}
SP is supported by the Science and Technology Facilities Council (STFC), grant number ST/Y509620/1. ET acknowledges funding from the HTM (grant TK202), ETAg (grant PRG3034) and the EU Horizon Europe (EXCOSM, grant No. 101159513). SP and TSL recognize funding support from the RCA program via UWA (01570/12105117). JL acknowledges support from the Leverhulme International Fellowship.

GAMA is a joint European-Australasian project based around a spectroscopic campaign using the Anglo-Australian Telescope. The GAMA input catalogue is based on data taken from the Sloan Digital Sky Survey and the UKIRT Infrared Deep Sky Survey. Complementary imaging of the GAMA regions was obtained by a number of independent survey programmes including GALEX MIS, VST KiDS, VISTA VIKING, WISE, Herschel-ATLAS, GMRT and ASKAP providing UV to radio coverage. GAMA is funded by the STFC (UK), the ARC (Australia), the AAO, and the participating institutions. The GAMA website is https://www.gama-survey.org/ .
We utilise data products partly based on the VISTA VIKING and VST KiDS data, which were based on observations made with ESO Telescopes at the La Silla Paranal Observatory under programme ID 179.A-2004 and programme ID 177.A-3016, respectively.

The IllustrisTNG simulations were undertaken with compute time awarded by the Gauss Centre for Supercomputing (GCS) under GCS Large-Scale Projects GCS-ILLU and GCS-DWAR on the GCS share of the supercomputer Hazel Hen at the High Performance Computing Center Stuttgart (HLRS), as well as on the machines of the Max Planck Computing and Data Facility (MPCDF) in Garching, Germany.

WAVES is a joint European-Australian project based
around a spectroscopic campaign using the 4-metre Multi-Object Spectroscopic Telescope. The WAVES input catalogue is based on data taken from the European Southern Observatory’s VST and VISTA telescopes (ID 179.A-2004 and ID 177.A-3016). Complementary imaging of the
WAVES regions is being obtained by a number of independent survey programmes including GALEX MIS, VST, WISE, Herschel-ATLAS, and ASKAP providing UV to radio coverage. WAVES is funded by the ARC (Australia) and the participating institutions. The WAVES website is \texttt{\href{https://wavesurvey.org}{https://wavesurvey.org}}. This work was supported by resources provided by the Pawsey Supercomputing Centre with funding from the Australian Government and the Government of Western Australia.

We have used \texttt{PYTHON}, and acknowledge the use of the packages \texttt{NUMPY} \citep{harris2020NArrayprogrammingNumPy}, \texttt{NUMBA} \citep{lam2015PSWLCIHNumbaLLVMbasedPython}, \texttt{SCIPY} \citep{virtanen2020NMSciPy10fundamental}, \texttt{PANDAS}, \citep{mckinney2010DataStructuresStatistical},
\texttt{ASTROPY} \citep{astropy}, and \texttt{MATPLOTLIB} \citep{hunter2007CSEMatplotlib2DGraphics} in this study.

\section*{Data Availability}

The medi-SURFS halo and subhalo catalogues and corresponding merger trees used in this work can be accessed from: \url{https://data.pawsey.org.au/download/WAVES/ mediSURFS_L210_N1536_HBTcatalogues.tar.gz}. Shark is a public code that can be found at \url{https: //github.com/ICRAR/shark/}. 

GAMA data is publicly availably on the GAMA website: \url{https://www.gama-survey.org}. 

The TNG300 simulation has published catalogs that can be found at: \url{https://www.tng-project.org}.

The Python package for the Nessie groupfinder can be found at: \url{https://github.com/TrystanScottLambert/nessie_py}.

The Kelpie groupfinder, and associated GAMA group catalogue can be found at: \url{https://github.com/sampsussex/kelpie}.



\bibliographystyle{mnras}
\bibliography{library} 




\appendix

\section{Purity and Efficiency Tuning}
\label{ap:EQ_tuning}
\begin{figure*}
    \centering
    \begin{subfigure}[b]{0.48\textwidth}
        \includegraphics[width=\textwidth]{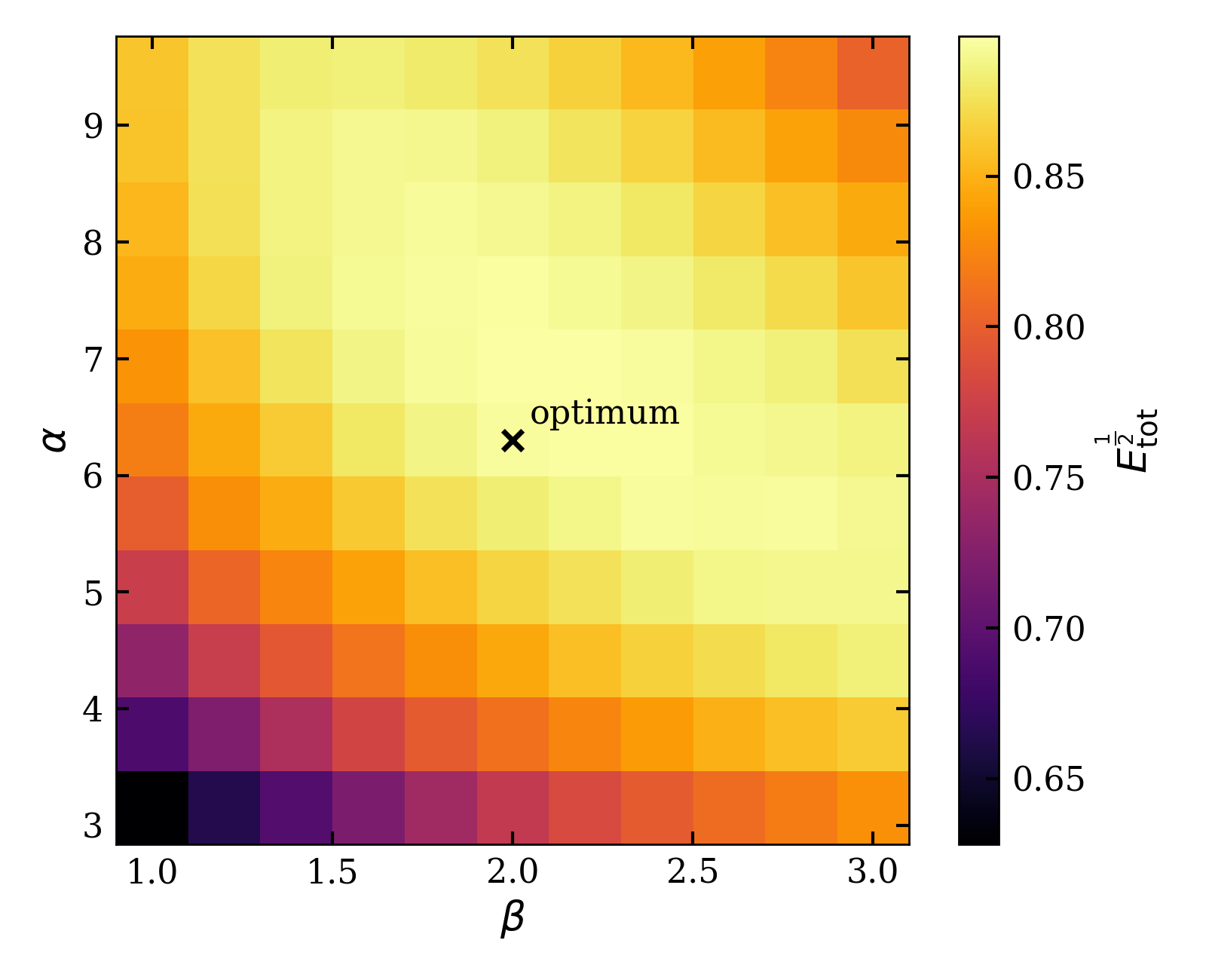}
        \caption{Kelpie, $E_{\rm tot}^{1/2}$}
        \label{plot:e_tot_map_kelpie}
    \end{subfigure}\hfill
    \begin{subfigure}[b]{0.48\textwidth}
        \includegraphics[width=\textwidth]{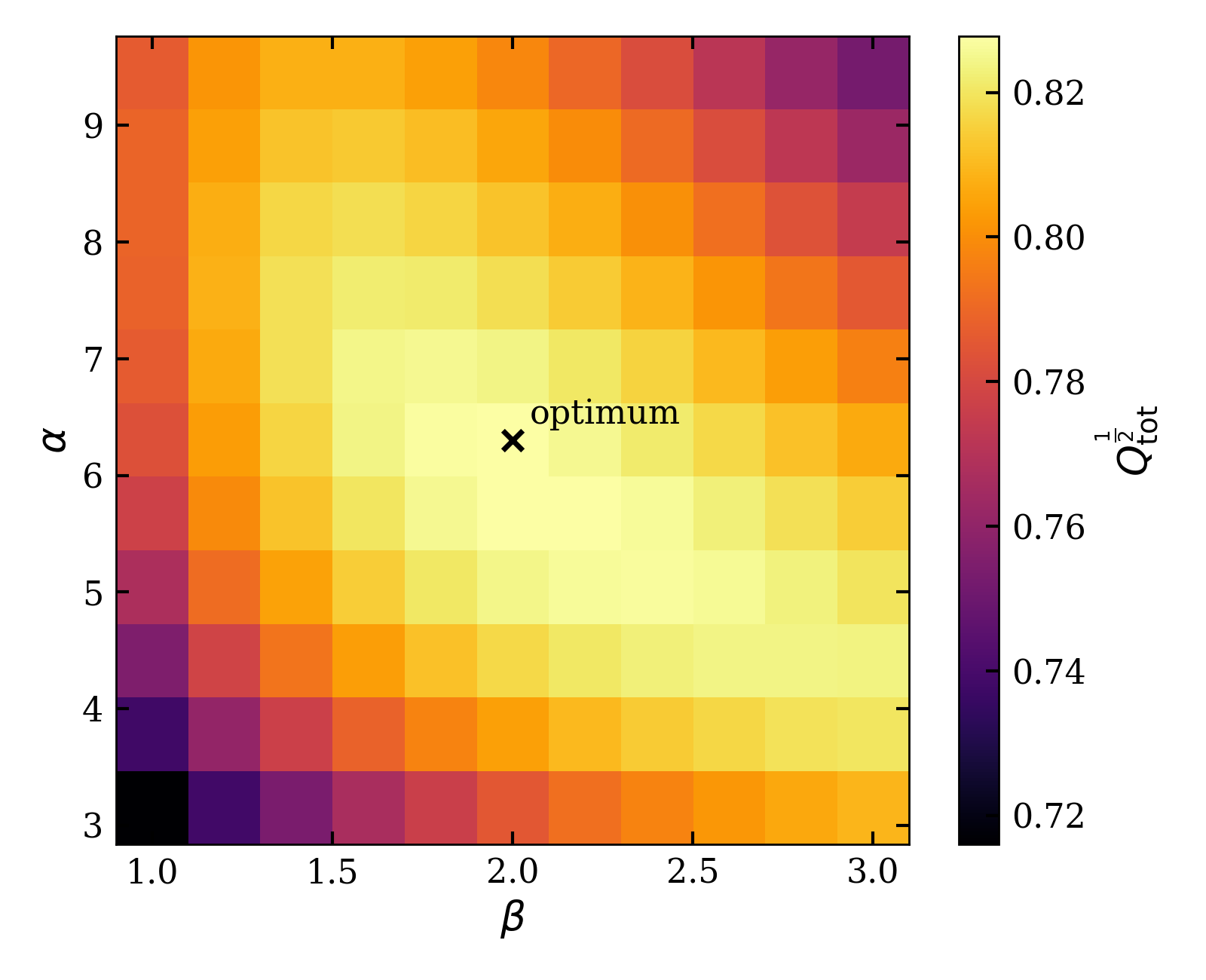}
        \caption{Kelpie, $Q_{\rm tot}^{1/2}$}
        \label{plot:q_tot_map_kelpie}
    \end{subfigure}

    \vspace{1em}

    \begin{subfigure}[b]{0.48\textwidth}
        \includegraphics[width=\textwidth]{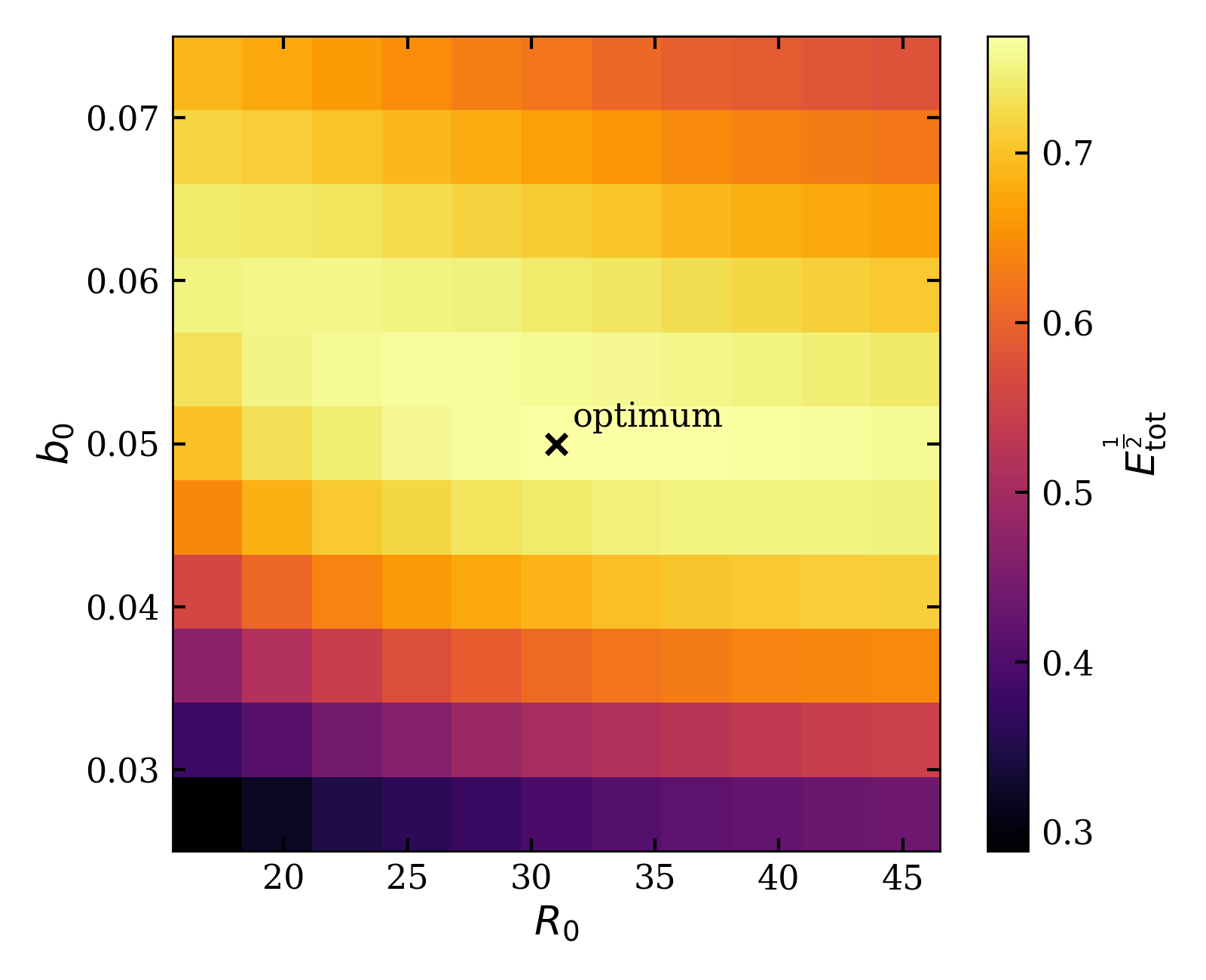}
        \caption{Nessie, $E_{\rm tot}^{1/2}$}
        \label{plot:e_tot_map_nessie}
    \end{subfigure}\hfill
    \begin{subfigure}[b]{0.48\textwidth}
        \includegraphics[width=\textwidth]{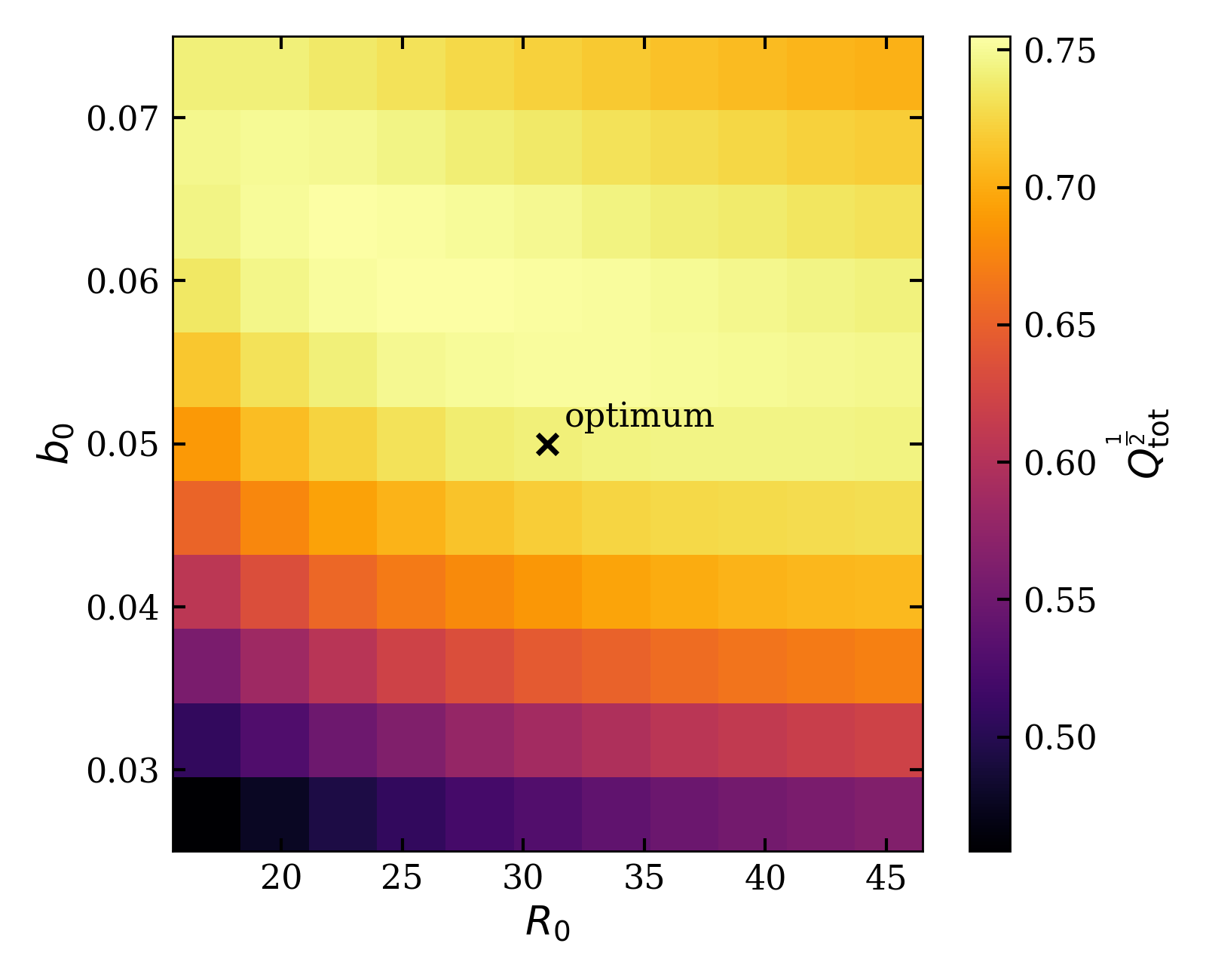}
        \caption{Nessie, $Q_{\rm tot}^{1/2}$}
        \label{plot:q_tot_map_nessie}
    \end{subfigure}

    \caption{Heatmaps of the bijective scoring metrics $E_{\rm tot}^{1/2}$ and $Q_{\rm tot}^{1/2}$ for the Kelpie (panels a and b; free parameters $\alpha$ and $\beta$) and Nessie (panels c and d; free parameters $R_0$ and $b_0$) groupfinders, each trained against Shark groups. Each parameter is varied by 50\% of its optimal $S_{\rm tot}^{1/4}$ value, marked with the black cross in the centre of each panel.}
    \label{plot:tuning_all}
\end{figure*}

Figure \ref{plot:tuning_all} shows the variation of the $E_{\rm tot}^{1/2}$ and $Q_{\rm tot}^{1/2}$ scores for the Nessie and Kelpie groupfinders trained on the Shark mock. The two groupfinders show broadly similar trends, with a consistent a diagonal degeneracy between the free parameters. However, their behaviour differs when the free parameters take higher values: Kelpie better maintains $E_{\rm tot}^{1/2}$ than $Q_{\rm tot}^{1/2}$ in this regime, whereas the opposite is true for Nessie. We interpret this as over-merging of groups becoming more significant for Nessie at these high values, whereas Kelpie gains more interlopers per group without nearly as much over-merging.

\section{Group Radii and Velocity Dispersions}
\label{ap:group_radii_vd}
\begin{figure*}
    \centering
    \includegraphics[width=\textwidth]{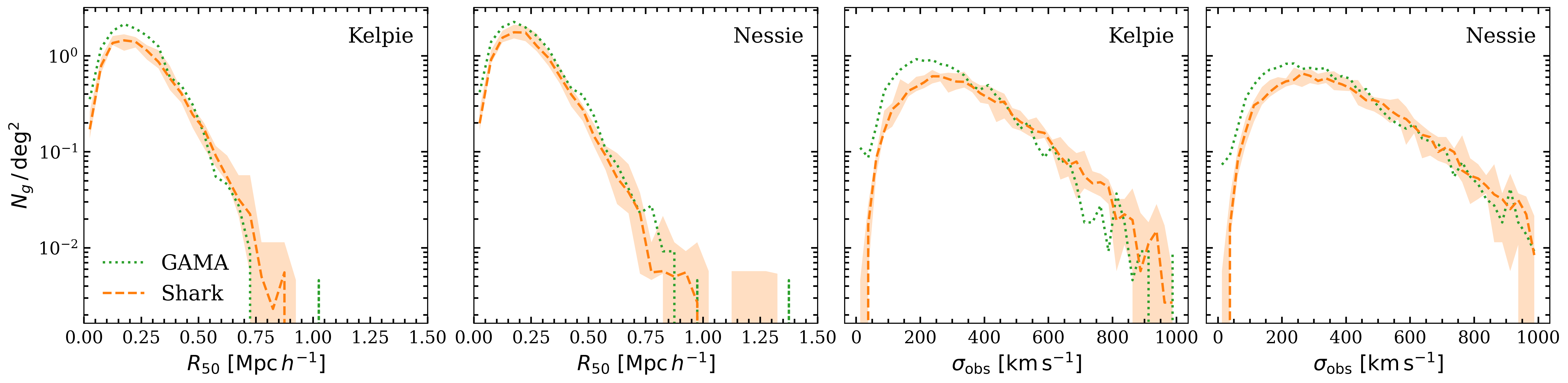}
    \caption{A comparison of the group number counts between the Shark and GAMA datasets for group profiles in radius and velocity dispersion. We use both the Kelpie and Nessie groupfinders. Errors (shaded regions) are calculated by subsampling the Shark mock volume to the area of GAMA, where we show the minimum and maximum values of the resampled regions. The dashed line is the value for the whole sample. Only groups with $\ge5$ members are shown. $R_{50}$ and $\sigma_{\rm obs}$ are described in Section \ref{sec:nessie_dynmass}.}
    \label{plot:sharks-gama-comp-r50-sigma}
\end{figure*}

Figure \ref{plot:sharks-gama-comp-r50-sigma} compares the radii and velocity dispersions of groups in the Shark mock and in GAMA, for groups found by both Kelpie and Nessie. The number counts of Kelpie group radii are more similar between GAMA and Shark than those of Nessie. At $R_{50} < 0.5\,h^{-1}$Mpc, both groupfinders show an excess of small groups in GAMA relative to Shark, and Kelpie shows a GAMA excess at nearly all group radii. The distribution of $\sigma_{\rm obs}$ is consistent for both groupfinders: Shark and GAMA agree for velocity dispersions above $\sim 400$\,km\,s$^{-1}$, but below this the GAMA counts are higher than those of Shark.

\section{Comparison to G3Cv10}
\label{ap:comp_g3c}
We do not use the G3C algorithm outlined in \citetalias{robotham2011MNRASGalaxyMassAssembly} in this study, as Nessie is expected to replace it in the \texttt{G3Cv11} version of the GAMA group catalogue. Comparing directly to the \texttt{G3Cv10} catalogue also introduces differences that do not originate in the groupfinding algorithm. The principal one is cosmology: \texttt{G3Cv10} assumes the cosmology of the Millennium $N$-body simulation used for the \citetalias{robotham2011MNRASGalaxyMassAssembly} GALFORM mocks ($H_0=100h$, $\Omega_{\rm M}=0.25$), whereas we adopt Planck15. There is also a change in target catalogue, from the $r_{\rm SDSS}$-based GAMA II selection \citep{liskeGalaxyMassAssembly2015}, for which \texttt{G3Cv10} was produced, to the $r_{\rm KiDS}$-based GAMA DR4 \citep{driver2022MNRASGalaxyMassAssembly} used here. The G23 region is not covered by the SDSS-based GAMA II selection, which reduces the usable area. With these factors in mind, this appendix compares the group catalogues we generate to the \texttt{G3Cv10} catalogue.

\subsection{Group number counts}

\begin{figure}
    \centering
    \includegraphics[width=\columnwidth]{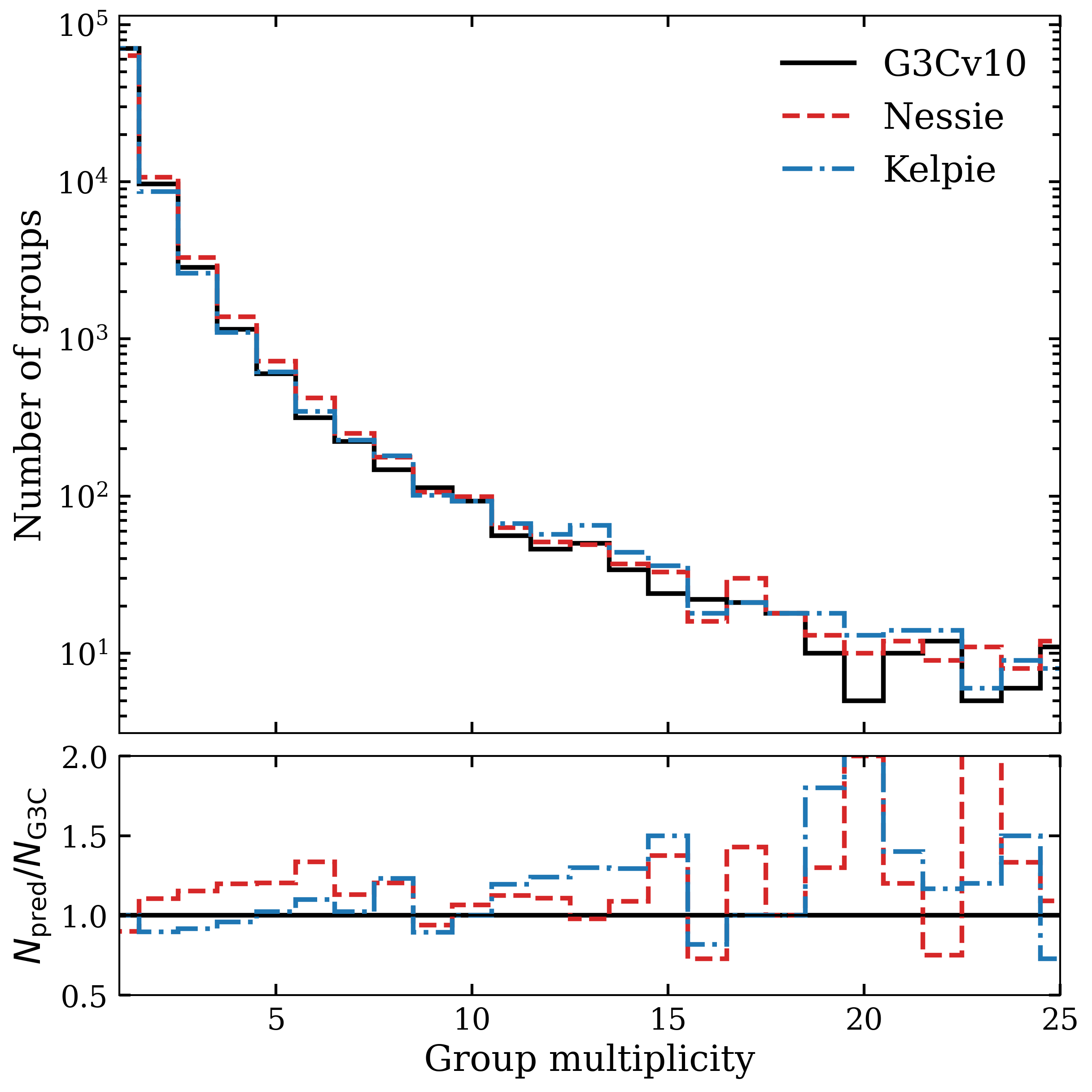}
    \caption{Group multiplicity in the GAMA equatorial regions, in a common sample defined by this work and the GAMA II selection. Groups were found by Kelpie, Nessie and \texttt{G3Cv10}, and a residual between the predicted groups (Nessie/Kelpie) and \texttt{G3Cv10} has been included.}
    \label{plot:hist_gc3}
\end{figure}

Figure \ref{plot:hist_gc3} shows a histogram of group multiplicity counts. This and the subsequent analysis use only the equatorial GAMA regions, and keep galaxies only when they are in both our GAMA DR4 selection and the \texttt{G3Cv10} selection. This matching is performed using the \texttt{uberID} to \texttt{CATAID} matches in the \texttt{gkvGamaIIMatchesv01} DMU. For clarity, a residual plot is shown.

At first inspection, it may be surprising that the Kelpie and G3C counts agree much better than the Nessie and G3C counts. This is largely a consequence of the cosmology assumed in tuning and execution, and the agreement with Kelpie should not be over-interpreted. The cosmology difference between \texttt{G3Cv10} (where $\Omega_{\rm M}=0.25$) and our Kelpie run (where $\Omega_{\rm M}=0.3121$) partly offsets the difference between the algorithms: on an equal cosmological footing, the Kelpie and \texttt{G3Cv10} catalogues would differ by more than they do here. Consistent with this, when Nessie is retrained on the GALFORM mock with $\Omega_{\rm M}=0.25$, its catalogue agrees much more closely with \texttt{G3Cv10}. This retraining of Nessie reduces the overall group number counts by $\sim10\%$ for a representative GAMA region. The cosmology of a groupfinding run has a significant effect on the catalogue, and comparisons between catalogues assuming different cosmologies must be interpreted with this in mind.

\subsection{Bijectively matched groups}
This section repeats the analysis of Section \ref{sec:stot_gama}, using the bijective matching $S_{\rm tot}^{1/4}$ score with the \texttt{G3Cv10} groups as the fiducial group set and the Kelpie and Nessie groups in turn as the predicted group set. The results are shown in Table \ref{tab:g3c_comp} for the galaxies common to the \texttt{G3Cv10} sample and our sample. Nessie is slightly more similar to \texttt{G3Cv10} than Kelpie is at every $N_g^{\rm min}$ (for example $S_{\rm tot}^{1/4}=0.90$ versus $0.89$ at $N_g^{\rm min}=3$), and the Kelpie catalogue is more similar to \texttt{G3Cv10} than to the Nessie catalogue for $N_g^{\rm min}=3$ and $5$. The scores for Kelpie against \texttt{G3Cv10} and against Nessie are nearly equal at $N_g^{\rm min}=10$. As in the previous section, the difference in cosmology is likely to drive these trends: Nessie tuned and optimised on GALFORM using the $\Omega_{\rm M}=0.25$ cosmology agrees with \texttt{G3Cv10} far more closely.

\begin{table}
\caption{Results of using the bijective matching scheme on Kelpie, Nessie and \texttt{G3Cv10} groups against each other, rather than against a fiducial mock group set, quantifying the similarity of the groupfinder catalogues. Galaxies and groups are included when they are in both the selection defined in Section \ref{sec:data_gama} and that of the \texttt{G3Cv10} catalogue, which covers the equatorial fields of GAMA II. The minimum multiplicity for the bijective matching scheme is given by $N_g^{\rm min}$.}
\label{tab:g3c_comp}
\centering
\begin{tabular}{|c|c|c|c|c|}
  \hline
  Comparison & $N_g^{\rm min}$ & $S_{\rm tot}^{1/4}$ & $E_{\rm tot}^{1/2}$ & $Q_{\rm tot}^{1/2}$\\
  \hline
  Kelpie vs \texttt{G3Cv10} & 3 & 0.89 & 0.90 & 0.88\\
  Nessie vs \texttt{G3Cv10} & 3 & 0.90 & 0.90 & 0.90\\
  Kelpie vs Nessie & 3 & 0.87 & 0.87 & 0.86\\
  \hline
  Kelpie vs \texttt{G3Cv10} & 5 & 0.88 & 0.91 & 0.85\\
  Nessie vs \texttt{G3Cv10} & 5 & 0.89 & 0.90 & 0.88\\
  Kelpie vs Nessie & 5 & 0.86 & 0.88 & 0.85\\
  \hline
  Kelpie vs \texttt{G3Cv10} & 10 & 0.88 & 0.92 & 0.84\\
  Nessie vs \texttt{G3Cv10} & 10 & 0.89 & 0.92 & 0.87\\
  Kelpie vs Nessie & 10 & 0.88 & 0.91 & 0.84\\
  \hline
\end{tabular}
\end{table}

\subsection{Dynamical masses of bijectively matched groups}
\begin{figure}
    \centering
    \includegraphics[width=0.8\columnwidth]{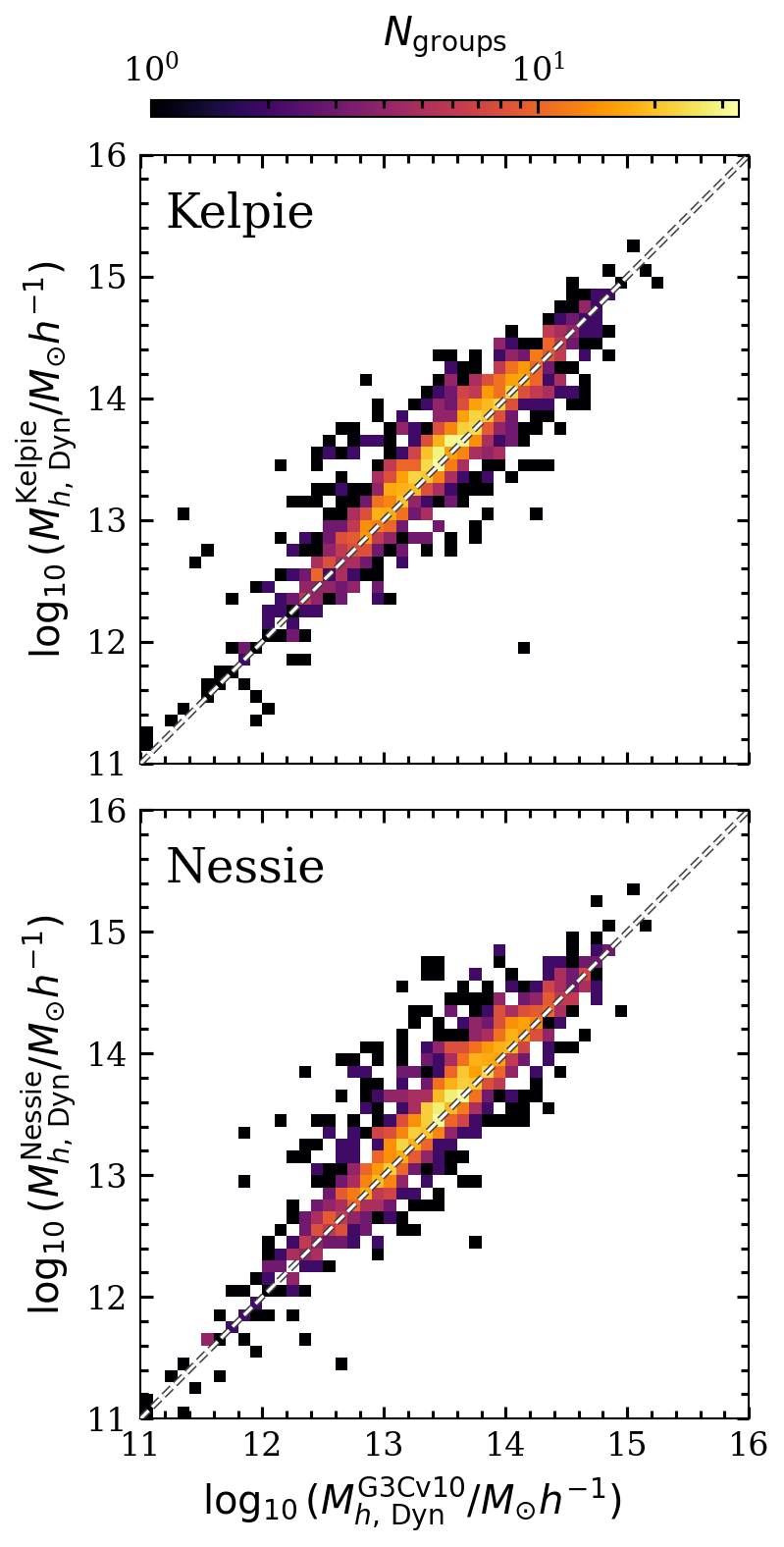}
    \caption{A comparison of the dynamical mass estimates of bijectively matched galaxy groups found by Kelpie and Nessie in the GAMA dataset, in the subsample covered by both our selection and that of the \texttt{G3Cv10} catalogue. Only groups with $\geq5$ members are shown, along with a dashed 1:1 line.}
    \label{plot:g3c_dyn_keplie_nessie_comp}
\end{figure}

Finally, we compare the dynamical masses of bijectively matched groups with five or more members in Figure \ref{plot:g3c_dyn_keplie_nessie_comp}. We generate the \texttt{G3Cv10} halo masses assuming a Planck15 cosmology, in keeping with the Nessie and Kelpie halo masses. There is strong agreement between all groupfinders, with some scatter. Between Kelpie and \texttt{G3Cv10}, $\Delta_{\rm median} = 0.07$\,dex and $\sigma_{\rm NMAD}=0.16$\,dex, while between Nessie and \texttt{G3Cv10}, $\Delta_{\rm median} = 0.08$\,dex and $\sigma_{\rm NMAD}=0.16$\,dex. The small systematic median offset is not present when comparing Kelpie to Nessie, as shown in Section \ref{sec:gama_halo_masses}.

\bsp	
\label{lastpage}
\clearpage
\end{document}